\documentclass[twocolumn,superscriptaddress,amsmath, amssymb, amsfonts,preprintnumbers,aps,prd,longbibliography,nofootinbib]{revtex4-2}

\usepackage{scalerel}
\usepackage{xcolor}
\usepackage{amsmath,amsfonts,amssymb}
\usepackage[small,bf,hang]{caption}
\usepackage{slashed}
\usepackage{latexsym,epsfig}
\usepackage{dsfont}
\usepackage{arydshln}
\usepackage{extarrows}
\usepackage{hyperref}
\usepackage{array}

\def\moth{\mathsurround=0pt}
\newdimen\zo \zo=0pt

\def\tick{\leaders\hrule height 0.5ex depth 0pt \hskip 0.5pt}
\def\upboxfill{$\moth \setbox\zo\hbox{\tick}%
\hskip 3pt\hbox to 0pt{$\tick$\hss}\hrulefill \hbox to 7.5pt{$\tick$\hss}$}

					\def\dtick{\leaders\hrule height .34pt depth 0.5ex \hskip 0.5pt}
					\def\downboxfill{$\moth \setbox\zo\hbox{\dtick}%
\hskip 2pt\hbox to 0pt{$\dtick$\hss}\hrulefill \hbox to 2pt{$\dtick$\hss}$}

			\def\bec{\begin{center}}
\def\ec{\end{center}}

\def\cG{{\cal G}}

\def\cT{{\cal T}}

\def\nn{\nonumber}

 \def\det{{\rm det\,}}
\def\be{\begin{equation}}
\def\ee{\end{equation}}
\def\bea{\begin{eqnarray}}
\def\eea{\end{eqnarray}}
\def\ba{\begin{array}}
\def\ea{\end{array}}

\begin{document}

\title{NS-NS string cosmology under the Carrollian limit}

\author{Romina Ballesteros} 
\email{romina.ballesteros@uss.cl}
\affiliation{Universidad San Sebastián, Facultad de Ingeniería, \\
	Bellavista 7, Recoleta, Santiago, Chile.}

\author{Eric Lescano}
\email{eric.lescano@ijs.si}
\affiliation{Jozef Stefan Institute,\\ Jamova 39, 1000 Ljubljana, Slovenia}
\affiliation{Instituto Superior Técnico,\\ Av. Rovisco Pais 1, 1049-001 Lisboa, Portugal}
\affiliation{Division of Theoretical Physics, Rudjer Bo\v{s}kovi\'c Institute, Bijeni\v{c}ka cesta 54, 10000 Zagreb, Croatia}

\author{Nahuel Miron-Granese} 
\email{nahuelmg@df.uba.ar}
\affiliation{Universidad de Buenos Aires, Facultad de Ciencias Exactas y Naturales, Departamento de Física, Ciudad Universitaria, 1428, Buenos Aires, Argentina.}
\affiliation{CONICET - Universidad de Buenos Aires, Instituto de Física de Buenos Aires (IFIBA), Ciudad Universitaria, 1428, Buenos Aires, Argentina.}

\author{Sergio Patiño-López} 
\email{sergio.patino@uacm.edu.mx}
\affiliation{Academia de Física, Universidad Autónoma de la Ciudad de México-Casa Libertad,\\ Ciudad
	de México, 09620, México.}

\begin{abstract}
	We study homogeneous cosmologies of the Carrollian limit of the NS--NS sector of supergravity coupled to matter. On a Bianchi I ansatz the limit acts as a constant rescaling of the lapse, compensated by a shift of the dilaton, and the reduced gravity--dilaton--two-form action coincides with the $O(9,9)$-invariant minisuperspace action of relativistic string cosmology. We derive the equations for the lapse, the spatial metric, the dilaton and the spatial two-form inherited from the Kalb--Ramond sector; a time-dependent two-form requires anisotropic expansion or anisotropic stresses, and the isotropic limit gives the Friedmann--Lema\^itre--Robertson--Walker system. Matter enters through its responses to the clock fields and to the degenerate spatial metric, of which the field equations probe only constrained combinations. For the Carrollian limit of a relativistic perfect fluid with timelike velocity, with energy density and pressure taken of the same order as in the small speed of light expansion, the energy density is carried by the clock response and the pressure by the response to the spatial metric; these responses can be written equivalently in terms of upper- or lower-index sources. The homogeneous system then maps onto relativistic string cosmology through an explicit dictionary and closes once the equation of state and the dilaton charge are specified.
\end{abstract}

\maketitle

\section{Introduction}

String cosmology provides an important framework in which the
low-energy effective actions of string theory can be studied in
connection with gravitational dynamics \cite{SC1}-\cite{SC3}.
In addition to the spacetime metric, the universal NS--NS sector
contains the Kalb--Ramond two-form and the dilaton. These fields
give rise to cosmological dynamics that extend beyond those of
Einstein gravity and have played a central role in scenarios such
as the pre-Big Bang model \cite{PreBB1}-\cite{PreBB4},
duality-invariant cosmologies \cite{DIC2}-\cite{DIC10}, and other
string-inspired descriptions of the early Universe
\cite{Others2,Others3}. In consequence, understanding the behavior of these degrees of freedom in non-Lorentzian regimes is a natural step in order to extend string cosmology beyond its relativistic formulation. Particularly, in this work we are interested in exploring Carrollian geometry, which has attracted considerable attention in recent years. Originally introduced through the ultra-relativistic contraction of the Poincaré algebra \cite{Poincare1}-\cite{Poincare2}, Carrollian geometry has emerged as a unifying framework in several areas of theoretical physics, including black-hole horizons \cite{BH1}-\cite{NearHorizon3}, flat-space holography \cite{FlatHolo1}-\cite{FlatHolo12}, celestial holography \cite{CeleHolo1}-\cite{CeleHolo5}, null reductions \cite{Null1}-\cite{Null4} and effective descriptions of ultra-relativistic gravitational systems \cite{Eff1}-\cite{Eff9}. In cosmology, the Carroll limit of the Friedmann equations and the constraints that Carroll symmetry imposes on perfect fluids were studied in \cite{deBoer}, and a kinetic theory of Carrollian fluids has recently been constructed in \cite{Chabirand}.

Recently, a Carrollian formulation of bosonic NS--NS and heterotic
supergravity was obtained through a systematic ultra-relativistic
expansion of the corresponding relativistic actions
\cite{BLP}-\cite{Eletter}. In this limit, the spacetime metric
is described in terms of a degenerate spatial metric and a
Carrollian clock field. The Kalb--Ramond sector also gives rise to
a spatial two-form and a Carrollian one-form, while the dilaton
continues to contribute to the dynamics. The resulting theory
provides a geometric framework for investigating the
ultra-relativistic regime of string effective actions and raises
the question of which characteristic structures of NS--NS
cosmology survive the Carrollian limit. The Carrollian limit of gravity is
an ultralocal limit, in which spatial derivatives are suppressed
\cite{Hartong15,BH3}, and on homogeneous backgrounds it is particularly
simple: leading-order Carroll gravity admits Kasner solutions and captures
the Belinski--Khalatnikov--Lifshitz dynamics near spacelike singularities
\cite{OlingPedraza}. As far as we know, string cosmology including the dilaton, the Kalb--Ramond field and its $O(d,d)$ structure has not been explored in this limit, and the homogeneous results of this work must be understood from this point of view.

The purpose of this work is to investigate homogeneous
cosmologies in Carrollian NS--NS supergravity coupled
to matter. Cosmological backgrounds provide a useful setting in
which to study the interplay between the degenerate Carrollian
geometry, the dilaton, the fields inherited from the
Kalb--Ramond sector, and the matter sources. A central aspect of this analysis is that the Carrollian constitutive relations constrain the variations of the geometric fields, and in consequence the field equations only probe constrained combinations of the matter responses.
Diffeomorphism invariance gives one conservation law for these
combinations, which on the homogeneous background is the string-frame
continuity equation; the kinetic model of Sec.~\ref{subsec:phasespace}
adds conservation laws for the individual moments.

We start constructing the matter coupling and then we formulate the corresponding kinetic description in phase space. We show that the
Carrollian geodesic flow preserves the coordinate-invariant
phase-space measure but not its dilaton-weighted version. Requiring
that particle number be conserved with respect to the
dilaton-weighted measure fixes a dilaton contribution to the
Boltzmann equation, and its moments lead to conservation laws weighted
by the dilaton. We do not integrate an explicit distribution function:
the energy-momentum tensors are proposed as the outcome of the phase-space
integration, and their form is fixed by the Carrollian limit of a
relativistic perfect fluid. In the homogeneous cosmological
setting the particle-number law fixes the number density, while the
field equations still require two closure relations, as in relativistic
string cosmology (Sec.~\ref{subsec:counting}). We take the matter to be the Carrollian limit of a
relativistic perfect fluid with timelike velocity, the timelike one of the
two Carrollian perfect fluids of \cite{Eff5}. Since the Carrollian
constitutive relations fix $\tau^\mu$ and $h^{\mu\nu}$ as functions of
$\tau_\mu$ and $h_{\mu\nu}$, the response of this fluid can be written
either through the upper-index tensors $T^{\mu\nu}$, $T^\mu$ or through
the lower-index tensors $T_{\mu\nu}$, $T_\mu$. Both representations give
the same effective sources, as they must, since they come from the same
action (Sec.~\ref{subsec:lowerrep}); they must therefore not be added. We also show that the
kinetic theory, built from the geodesic flow of the parent metric,
contains besides the Carrollian connection a force produced by
the extrinsic curvature of the constant-time slices. With it, the kinetic
conservation law reproduces the continuity equation with pressure work,
and it is compatible with the field equations for any equation of state
when the particles carry no dilaton charge, as geodesic particles do.
When the matter is the
Carrollian limit of an ordinary perfect fluid, we show that, in agreement
with the small speed of light expansion of energy-momentum tensors in
\cite{Eff5}, the energy density is carried by the clock response and the
pressure by the response to the spatial metric. With the energy density
and the pressure of the parent fluid taken of the same order, as in
\cite{Eff5}, both remain finite, and the equation of state of the parent
fluid is preserved by the limit.

The clock-field sources introduce a further distinction between
the matter responses. Since the temporal clock fields are
subject to the Carrollian constitutive relations, the lapse
variation probes a specific combination of the independent
clock sources rather than a single energy density. Similarly,
the scale-factor equation depends on the combination of spatial
stress responses selected by the constrained variation of the
spatial metric. Keeping these contributions distinct is
essential for obtaining a consistent set of cosmological
equations and for interpreting their matter dependence.

On the gravitational side, we work with the full Carrollian
Lagrangian, which contains the curvatures built from both the
$\mathcal{O}(w^2)$ and the $\mathcal{O}(1)$ parts of the expanded
connection, where $w=\frac{1}{c}$. We do not impose the Carrollian compatibility
conditions: as expected for Carroll structures whose vector field does not
preserve the spatial metric \cite{FigueroaNL}, on a homogeneous Bianchi I
background they hold only for a static spatial geometry, which we verify
explicitly. We work with a Bianchi I
ansatz rather than an isotropic one, because a time-dependent spatial
two-form is incompatible with $SO(9)$ isotropy. On this
ansatz the expansion of the relativistic action in $w$ truncates, because
the limit acts as a constant rescaling of the lapse compensated by the
shift of the dilaton, and
the reduced gravity--dilaton--two-form action coincides with the
$O(9,9)$-invariant minisuperspace action of relativistic string
cosmology. We derive the homogeneous equations governing the lapse,
spatial metric, dilaton and spatial two-form, together with a
consistency condition that follows from time reparametrization
invariance, and we show that in the isotropic limit the two-form flux
must vanish for isotropic matter. We then specialize to the
spatially flat Friedmann--Lema\^itre--Robertson--Walker (FLRW) case,
derive the matter conservation laws and compare the resulting system with
relativistic string cosmology: the vacuum sector is the same, and for the
Carrollian limit of a relativistic perfect fluid the matter sector maps
onto the relativistic one through an explicit dictionary, including the
kinetic description. Under a counting of the degrees of freedom we
find that, as in the relativistic theory, two relations are needed to close the system. For the Carrollian perfect fluid they are the equation of state inherited from the relativistic fluid and the dilaton charge of the matter. Finally, we
discuss the duality properties of the reduced action: the gravitational
sector inherits the $O(9,9)$ symmetry of the relativistic minisuperspace,
including the Kalb--Ramond field, whereas the transformation of the
matter responses remains to be specified.

The paper is organized as follows. In Sec.~\ref{sec:review}, we review the
NS--NS action and its Carrollian expansion, and we collect the constrained
variations of the geometric fields and the effective responses they define. In
Sec.~\ref{sec:matter}, we construct the matter coupling and derive the Noether
identities of the gravitational and matter sectors. In
Sec.~\ref{subsec:phasespace}, we develop the phase-space formulation, from which
the dilaton-weighted conservation laws follow, and we introduce the upper- and
lower-index representations of the timelike Carrollian fluid. In Sec.~\ref{sec:ansatz}, we impose the homogeneous
Bianchi I ansatz, reduce the full Carrollian action, derive the equations of
motion and their isotropic limit, and introduce the homogeneous matter sources
together with their conservation equations. In Sec.~\ref{sec:dynamics}, we
compare the resulting system with relativistic string cosmology, count equations
and unknowns, and discuss the duality of the reduced action. Finally, Sec.~\ref{sec:discussion} summarizes the main results and
discusses possible directions for future research. Four appendices collect the
details of the Noether identities, the moment equations of the Boltzmann
equation, the truncation of the $w$-expansion on the cosmological ansatz,
and the spacelike Carrollian fluid.

\section{Carrollian NS-NS supergravity}

In subsection \ref{sec:review} we review the Carrollian formulation of the universal NS-NS sector obtained in \cite{BLP}, keeping only the ingredients used in the rest of the paper. In subsection \ref{sec:bianchi} we collect the constrained variations of the geometric fields and the effective responses they define.

\subsection{Review: Carrollian expansion of the NS-NS sector}
\label{sec:review}
We start by considering the universal NS-NS sector of the low energy limit of superstring theory, 
\bea
S_{\rm NS-NS} = \int d^{10}x \sqrt{-\hat g} e^{-2 \hat \phi} (\hat R + 4 \partial_{\mu} \hat \phi \partial^{\mu} \hat \phi - \frac{1}{12} {\hat H}^2)
\eea
where $\sqrt{-\hat g}$ is the determinant of the relativistic metric $\hat g_{\mu \nu}$, $\hat H_{\mu \nu \rho} = 3 \partial_{[\mu} \hat B_{\nu \rho]}$ is the relativistic curvature of the Kalb-Ramond field and $\hat \phi$ is the relativistic dilaton. 

At the Lagrangian level we impose the following Carrollian ansatz for the metric (and inverse metric) tensor,
\bea
\hat g_{\mu \nu} & = & h_{\mu \nu} - \frac{1}{w^2} \tau_{\mu} \tau_{\nu} \, , \\
\hat g^{\mu \nu} & = & h^{\mu \nu} - w^2 \tau^{\mu} \tau^{\nu} \, , 
\label{Metric}
\eea
where $w=1/c$, so that the Carrollian limit is $w\to\infty$. The Carrollian constitutive relations are
\bea
\label{CR1}
\tau_{\mu} h^{\mu \nu} & = & \tau^{\mu} h_{\mu \nu} = 0 \, , \\
\tau_{\mu} \tau^{\mu} & = & 1 \, , \\
\tau_{\mu} \tau^{\rho} + h_{\mu \nu} h^{\nu \rho} & = & \delta_{\mu}^{\rho} \, ,
\label{CR3}
\eea
where the geometric variables are the Carrollian clock one-form $\tau_\mu$, the Carrollian vector $\tau^{\mu}$, the degenerate spatial metric $h_{\mu\nu}$ and $h^{\mu \nu}$. The Carrollian ansatz for the relativistic B-field contains two fundamental fields, a two-form $b_{\mu \nu}$ and a one-form $A_{\mu}$, i.e.,  
\bea
\hat B_{\mu \nu} = b_{\mu \nu} + 2 \tau_{[\mu} A_{\nu]} \, , 
\label{B}
\eea
where $A_{\mu} \tau^{\mu}=0$. The ansatz for the dilaton is given by
\bea
\hat \phi = \frac12 \ln{w} + \varphi \, .
\label{scaling}
\eea
The fields $h_{\mu \nu},h^{\mu \nu},\tau_{\mu},\tau^{\mu}$ together with the dilaton $\varphi$, the Carrollian one-form $A_\mu$ and the spatial two-form $b_{\mu\nu}$  characterize the finite theory obtained after taking the ultra-relativistic limit. 

On the ansatz (\ref{Metric}), the Levi-Civita connection of $\hat g_{\mu\nu}$ expands as
\bea
\hat \Gamma_{\mu \nu}^{\rho} = w^2 \hat \Gamma^{(2) \rho}_{\mu \nu} + \Gamma_{\mu \nu}^{\rho} + w^{-2} \hat \Gamma^{(-2)\rho}_{\mu \nu}  \, ,
\label{GammaExpansion}
\eea
with
\bea
\Gamma_{\mu \nu}^{\rho} & = & \frac12 \tau^{\rho} \tau^{\sigma} \Big(2 \partial_{(\mu}(\tau_{\nu)} \tau_{\sigma}) - \partial_{\sigma}(\tau_{\mu} \tau_{\nu}) \Big) \nn \\ && + \frac12 h^{\rho \sigma} \Big(2 \partial_{(\mu} h_{\nu) \sigma}  - \partial_{\sigma}(h_{\mu \nu}) \Big) \, ,
\label{Connection} \\
\hat \Gamma^{(2) \rho}_{\mu \nu} & = & -\frac12 \tau^{\rho} \tau^{\sigma} \Big(2 \partial_{(\mu} h_{\nu) \sigma} - \partial_{\sigma} h_{\mu \nu} \Big) \, , \nn \\
\hat \Gamma^{(-2) \rho}_{\mu \nu} & = & -\frac12 h^{\rho \sigma} \Big(2 \partial_{(\mu}(\tau_{\nu)} \tau_{\sigma}) - \partial_{\sigma}(\tau_{\mu} \tau_{\nu}) \Big) \, .
\label{GammaPieces}
\eea
Since the $w^{2}$ and $w^{-2}$ pieces transform as tensors under diffeomorphisms \cite{BLP}, the ${\cal O}(1)$ piece $\Gamma^\rho_{\mu\nu}$ is itself a torsionless affine connection. It is the Carrollian connection used throughout this work: $\nabla_\mu$ denotes its covariant derivative, acting on each index in the usual way. The curvatures $\hat R^{(2)}_{\epsilon\nu}$ and $\hat R^{(0)}_{\epsilon\nu}$ that appear in the Lagrangian below are the coefficients of $w^2$ and $w^0$ in the expansion of the Ricci tensor $\hat R_{\epsilon\nu}$ of the full connection (\ref{GammaExpansion}) (see \cite{BLP} for their explicit form). In particular, $\hat R^{(0)}_{\epsilon\nu}$ receives contributions from $\Gamma$ and also from products of $\hat\Gamma^{(2)}$ and $\hat\Gamma^{(-2)}$, and $\hat R^{(2)}_{\epsilon\nu}$ is built from $\hat\Gamma^{(2)}$ and $\Gamma$.

Let us observe that the connection $\Gamma$ is not compatible with the Carrollian fields. The relativistic compatibility $\hat\nabla_\mu\hat g_{\nu\rho}=\hat\nabla_\mu\hat g^{\nu\rho}=0$, expanded in $w$, determines the non-metricities
\bea
\nabla_{\mu} (\tau_{\nu} \tau_{\rho})\, ,\qquad
\nabla_{\mu} (\tau^{\nu} \tau^{\rho})\, ,\qquad
\nabla_{\mu} h_{\nu \rho}\, ,\qquad
\nabla_{\mu} h^{\nu \rho}
\label{NonMetricityGeneral}
\eea
as explicit functions of $(\tau_\mu,h_{\mu\nu})$ and their first derivatives \cite{BLP}. These expressions are not additional conditions on the fields: they hold identically for any configuration satisfying the constitutive relations (\ref{CR1})--(\ref{CR3}), and in this work we only need their evaluation on the cosmological ansatz, Eq.~(\ref{NonMetricityCosmo}) below. It is usual to impose in addition the so-called Carrollian compatibility conditions, $\nabla_{\mu} h_{\nu \rho} = 0$ and $\nabla_{\mu} \tau^{\nu} = 0$, which further constrain the geometry and simplify the Lagrangian \cite{Eletter}. As we show in Sec.~\ref{sec:nonmetricity}, these conditions are not satisfied on a homogeneous expanding background, and hold only when the spatial metric is static. We therefore do not impose them in our analysis.

The Lagrangian can be written as
\bea
S_0 & = & \int d^{10}x \Omega_{c} e^{-2\varphi} (\hat R^{(2)}_{\epsilon \nu} h^{\epsilon \nu} - \tau^{\epsilon} \tau^{\nu} \hat R^{(0)}_{\epsilon \nu} - 4 \partial_{\mu} \varphi \partial_{\nu} \varphi \tau^{\mu} \tau^{\nu} 
\nn \\
&& + \frac{1}{4} \tau^{\mu} \tau^{\nu} h^{\rho \sigma} h^{\gamma \epsilon} h_{\mu \rho \gamma} h_{\nu \sigma \epsilon} 
+ \frac{1}{2} \tau^{\mu} \tau^{\nu} f_{\mu \rho \sigma} h^{\rho \gamma} h^{\sigma \epsilon} h_{\nu \gamma \epsilon} 
\nn \\ &&
+ \frac{1}{4} \tau^{\mu} \tau^{\nu} f_{\mu \rho \sigma} f_{\nu \gamma \epsilon} h^{\rho \gamma} h^{\sigma \epsilon}) =  \int d^{10}x \Omega_{c} e^{-2 \varphi} L_{0}\, ,
\label{LagrangianFull}
\eea
where $\Omega_{c}$ is the Carrollian determinant and
\bea
h_{\mu \nu \rho} & = & 3 \partial_{[\mu} b_{\nu \rho]} \, , \\ f_{\mu \nu \rho} & = & 6 A_{[\mu} \nabla_{\nu} \tau_{\rho]} - 6 \nabla_{[\mu} A_{\nu} \tau_{\rho]} \, . 
\eea

There are two properties of $\Omega_c$ and $\Gamma$ that we use throughout this work. The Carrollian determinant transforms under variations of the geometric fields as
\bea
\delta\Omega_c=\Omega_c\Big(\frac12 h^{\mu\nu}\delta h_{\mu\nu}+\tau^\mu\delta\tau_\mu\Big)\, ,
\label{deltaOmega}
\eea
and the trace of the connection (\ref{Connection}) is a gradient: the terms antisymmetric under $\rho\leftrightarrow\sigma$ drop out and, using $\tau^\rho\tau_\rho=1$ and (\ref{deltaOmega}),
\bea
\Gamma^{\rho}_{\rho\mu}
=\tau^{\sigma}\partial_\mu\tau_\sigma+\frac12 h^{\rho\sigma}\partial_\mu h_{\rho\sigma}
=\partial_\mu\ln\Omega_c \, .
\label{TraceGamma}
\eea
Eq.~(\ref{TraceGamma}) holds for any configuration satisfying the constitutive relations (\ref{CR1})--(\ref{CR3}), even though $\Gamma$ is not metric compatible. Consequently $\nabla_\mu V^\mu=\Omega_c^{-1}\partial_\mu(\Omega_c V^\mu)$ for any vector, which allows the Noether identities of Sec.~\ref{sec:matter} and the moment equations of Sec.~\ref{subsec:phasespace} to be written as covariant divergences.

\subsection{Constrained variations and effective responses}
\label{sec:bianchi}

We define the responses of the gravitational action
$S_{0}=\int d^{D}x\,\Omega_{c}e^{-2\varphi}L_{0}$,
\bea
G^{\mu\nu} & = & \frac{e^{2\varphi}}{\Omega_{c}}\frac{\delta S_{0}}{\delta h_{\mu\nu}} \, , \ \\
G_{\mu\nu} & = & \frac{e^{2\varphi}}{\Omega_{c}}\frac{\delta S_{0}}{\delta h^{\mu\nu}} \, , \ \\
G^{\mu} & = & \frac{e^{2\varphi}}{\Omega_{c}}\frac{\delta S_{0}}{\delta\tau_{\mu}} \, , \ \\
G_{\mu} & = & \frac{e^{2\varphi}}{\Omega_{c}}\frac{\delta S_{0}}{\delta\tau^{\mu}} \, , \ \\
\cG_{b}^{\mu\nu} & = & \frac{e^{2\varphi}}{\Omega_{c}}\frac{\delta S_{0}}{\delta b_{\mu\nu}} \, , \\
\cG_{A}^{\mu} & = & \frac{e^{2\varphi}}{\Omega_{c}}\frac{\delta S_{0}}{\delta A_{\mu}} \, , \\
\cG_{\varphi} & = & \frac{e^{2\varphi}}{\Omega_{c}}\frac{\delta S_{0}}{\delta\varphi} \, ,
\label{GravSources}
\eea
with $G^{\mu\nu}$, $G_{\mu\nu}$ symmetric and $\cG_{b}^{\mu\nu}$ antisymmetric. The factor $e^{2\varphi}$ removes the dilaton weight of the measure $\Omega_c e^{-2\varphi}$, and is chosen to match the normalization of the matter sources in Sec.~\ref{sec:matter}.

The variations $\delta \tau^{\mu}$ and $\delta h^{\mu\nu}$ are not independent, they can be written in terms of $\delta \tau_{\mu}$ and $\delta h_{\mu \nu}$ by varying the constitutive relations (\ref{CR1})--(\ref{CR3}), namely
\bea
\delta \tau^{\mu} & = & \delta \tau^{\rho} \delta^{\mu}_{\rho} 
\nn \\
& = & \delta \tau^{\rho} (h_{\rho \sigma} h^{\sigma \mu} + \tau_{\rho} \tau^{\mu}) 
\nn \\
& = & - \tau^{\rho} \delta h_{\rho \sigma} h^{\sigma \mu} - \tau^{\rho} \delta \tau_{\rho} \tau^{\mu} \, , \\
\delta h^{\mu\nu} & = & - h^{\mu\rho} h^{\nu\sigma} \delta h_{\rho\sigma} - 2 \tau^{(\mu} h^{\nu)\rho} \delta \tau_{\rho} \, .
\label{ConstrainedVariations}
\eea

Thus, only the effective combinations
\bea
\cG^{\rho\sigma} & = & G^{\rho\sigma}-h^{\mu\rho}h^{\nu\sigma}G_{\mu\nu}-\tau^{(\rho}h^{\sigma)\mu}G_{\mu} \, , \nn\\
\cG^{\rho} & = & G^{\rho}-2\tau^{\mu}h^{\nu\rho}G_{\mu\nu}-\tau^{\rho}\tau^{\mu}G_{\mu} \, ,
\label{GravEffective}
\eea
are probed by independent variations. The same constrained variations will be used for the matter sources in Sec.~\ref{sec:matter}.

\section{Matter coupling and Noether identities}
\label{sec:matter}

\subsection{Inclusion of matter from a matter Lagrangian}
We start by coupling an arbitrary matter Lagrangian to the action (\ref{LagrangianFull}),
\bea
S = S_0 + S_{\rm matter}
\eea
where
\bea
S_{\rm matter}=\int d^{10}x\, \Omega_{c} e^{-2 \varphi} L_{\rm matter} \, .\label{matter-action}
\eea

We consider the following sources,
\bea
T^{\mu \nu} & = & \frac{2e^{2\varphi}}{\Omega_{c}} \frac{\delta S_{\rm matter}}{\delta h_{\mu \nu}}\, , \ \label{Sources-beginning}\\
T_{\mu \nu} & = & -\frac{2e^{2\varphi}}{\Omega_{c}} \frac{\delta S_{\rm matter}}{\delta h^{\mu \nu}}\, , \ \label{Sources-2}\\
T^{\mu} & = & - \frac{e^{2\varphi}}{\Omega_{c}} \frac{\delta S_{\rm matter}}{\delta \tau_{\mu}}\, , \ \label{Sources-3}\\
T_{\mu} & = & - \frac{e^{2\varphi}}{\Omega_{c}} \frac{\delta S_{\rm matter}}{\delta \tau^{\mu}}\, , \ \label{Sources-4}\\
J^{\mu \nu} & = & - \frac{e^{2\varphi}}{\Omega_{c}}\frac{\delta S_{\rm matter}}{\delta b_{\mu\nu}}\, , \label{Sources-5}\\
J^{\mu} & = & - \frac{e^{2\varphi}}{\Omega_{c}}\frac{\delta S_{\rm matter}}{\delta A_{\mu}}\, , \label{Sources-6}\\
\sigma & = & - \frac{e^{2\varphi}}{\Omega_{c}}\frac{\delta S_{\rm matter}}{\delta\varphi} \, .
\label{Sources-end}
\eea
Two conventions are built into these definitions. First, the factor $e^{2\varphi}$ removes the dilaton weight of the measure in (\ref{matter-action}), so that for $L_{\rm matter}$ independent of $\varphi$ the sources depend on the dilaton only through the matter fields. With this normalization, the sources are identified with the kinetic moments of Sec.~\ref{subsec:phasespace}, which obey dilaton-weighted conservation laws. Second, the signs and the factor $2$ of the spatial stress responses are those of the relativistic string-frame energy-momentum tensor,
\bea
\hat T^{\mu\nu}=\frac{2e^{2\hat\phi}}{\sqrt{-\hat g}}\frac{\delta S}{\delta\hat g_{\mu\nu}}\, ,
\qquad
\hat T_{\mu\nu}=-\frac{2e^{2\hat\phi}}{\sqrt{-\hat g}}\frac{\delta S}{\delta\hat g^{\mu\nu}}\, ,
\label{RelativisticT}
\eea
where the dilaton factor removes the weight $e^{-2\hat\phi}$ of the string-frame measure. With these signs the spatial stresses are positive for ordinary matter: for the kinetic moment of Sec.~\ref{subsec:phasespace}, $T^{\mu\nu}v_\mu v_\nu=\int (p^\mu v_\mu)^2 f\geq0$ for any $v_\mu$, so that the pressure defined below is non-negative. Using (\ref{ConstrainedVariations}), the variation of the matter action reads
\bea
\delta S_{\rm matter}&=&-\int d^{10}x\,\Omega_c e^{-2\varphi}\Big(\cT^{\rho\sigma}\delta h_{\rho\sigma}+\cT^{\rho}\delta\tau_{\rho}
\nn\\
&&+J^{\mu\nu}\delta b_{\mu\nu}+J^\mu\delta A_\mu+\sigma\delta\varphi\Big)
\nn\\
&&+\int d^{10}x\,E_\Psi\delta\Psi\, ,
\label{MatterVariation}
\eea
where $\Psi$ denotes the matter fields and $E_\Psi=\delta S_{\rm matter}/\delta\Psi$, so that, as in the case of pure gravity, the effective matter sources probed by independent variations are
\bea
\cT^{\rho\sigma} & = & -\frac12\Big(T^{\rho\sigma}+h^{\mu\rho}h^{\nu\sigma}T_{\mu\nu}\Big)-\tau^{(\rho}h^{\sigma)\mu}T_{\mu} \, ,
\label{EffectiveT2} \\
\cT^{\rho} & = & T^{\rho}-\tau^{\mu}h^{\nu\rho}T_{\mu\nu}-\tau^{\rho}\tau^{\mu}T_{\mu} \, .
\label{EffectiveT1}
\eea

Combining this variation with the one of the gravitational sector (\ref{GravSources}), the field equations in presence of matter can be written as
\bea
\cG^{\rho\sigma}-\cT^{\rho\sigma} & = & 0\, , \\
\cG^{\rho}-\cT^{\rho} & = & 0 \, , \\
\cG_{b}^{\mu\nu}-J^{\mu\nu} & = & 0 \, , \\
\cG_{A}^{\mu}-J^{\mu} & = & 0 \, , \\
\cG_{\varphi}-\sigma & = & 0 \, , \\
E_{\Psi} & = & 0 \, .
\label{FieldEquations}
\eea

It is important to mention that the individual tensors $T^{\mu\nu}$ and $T_{\mu\nu}$, as well as the individual vectors $T^\mu$ and $T_\mu$, are not fixed separately by the gravitational equations. In fact, they are not uniquely defined by the matter action either: since the constitutive relations (\ref{CR1})--(\ref{CR3}) determine $\tau^\mu$ and $h^{\mu\nu}$ as functions of $\tau_\mu$ and $h_{\mu\nu}$, any $L_{\rm matter}$ can be rewritten so that it depends on the lower-index fields only, or on the upper-index fields only, without changing the action. The previous rewritings move contributions between the upper- and lower-index sources, while the effective combinations (\ref{EffectiveT2}) and (\ref{EffectiveT1}) remain unchanged. We exhibit this explicitly for the Carrollian perfect fluid in Sec.~\ref{subsec:phasespace}.

\subsection{Noether identities}
\label{subsec:noether-matter}

We start by deriving the identity that follows from the diffeomorphism invariance of the gravitational action, and then we derive the analogous identity for the matter action. Both computations are essentially the same, and the details are collected in Appendix~\ref{app:noether}.

Diffeomorphism invariance of the full Carrollian super-gravity action (\ref{LagrangianFull}) reads $\delta_{\xi}S_{0}=0$. Using (\ref{deltaOmega}), the variation of the action can be written in terms of the gravitational responses and the Lie derivatives of the relevant field according to
\begin{eqnarray}
	\delta_{\xi}S_{0} &=& \int d^{D}x\,\Omega_{c}e^{-2\varphi}\Big(G^{\mu\nu}L_{\xi}h_{\mu\nu}+G_{\mu\nu}L_{\xi}h^{\mu\nu}
	\nn\\
	&&+G^{\mu}L_{\xi}\tau_{\mu}+G_{\mu}L_{\xi}\tau^{\mu}+\cG_{b}^{\mu\nu}L_{\xi}b_{\mu\nu}
	\nn\\
	&&+\cG_{A}^{\mu}L_{\xi}A_{\mu}+\cG_{\varphi}L_{\xi}\varphi\Big). \label{diffeo_invariance}
\end{eqnarray}

$S_{0}$ depends on $b_{\mu\nu}$ only through $h_{\mu\nu\rho}$, the $b$-gauge invariance holds off shell and, in turn,
\bea
\partial_{\mu}\big(\Omega_{c}e^{-2\varphi}\cG_{b}^{\mu\nu}\big)=0
\label{BianchiGauge}
\eea
identically.

The expansion of the Lie derivatives, the collection of terms and the integration by parts of (\ref{diffeo_invariance}) give the Carrollian contracted Bianchi identity,
\bea
\nabla_{\rho}\big(e^{-2\varphi}\mathfrak{G}^{\rho}{}_{\lambda}\big)  &=& e^{-2\varphi}\Big(\cG^{\rho\sigma}\nabla_{\lambda}h_{\rho\sigma}+\cG^{\rho}\nabla_{\lambda}\tau_{\rho}\nn\\
&&+\cG_{A}^{\mu}\nabla_{\lambda}A_{\mu}+\cG_{b}^{\mu\nu}h_{\lambda\mu\nu}+\cG_{\varphi}\partial_{\lambda}\varphi\Big) \, ,
\label{BianchiIdentity}
\eea
where
\begin{eqnarray}
	\mathfrak{G}^{\rho}{}_{\lambda} = 2\cG^{\rho\sigma}h_{\sigma\lambda}+\cG^{\rho}\tau_{\lambda}+\cG_{A}^{\rho}A_{\lambda} \, .
	\label{BianchiCurrent}
\end{eqnarray}

Since no equation of motion is used, the result holds for all configurations of $(\tau_{\mu},h_{\mu\nu},b_{\mu\nu},A_{\mu},\varphi)$ satisfying the constitutive relations (\ref{CR1})--(\ref{CR3}).

Analogously, the diffeomorphism invariance of the matter action (\ref{matter-action}) gives an identity among the sources (\ref{Sources-beginning})--(\ref{Sources-end}). Under an infinitesimal diffeomorphism the geometric fields transform with the Lie derivative, which for a torsionless connection can be written as
\bea
L_\xi h_{\mu\nu}&=&\xi^\rho\nabla_\rho h_{\mu\nu}+2h_{\rho(\nu}\nabla_{\mu)}\xi^\rho\, ,\nn\\
L_\xi\tau_\mu&=&\xi^\rho\nabla_\rho\tau_\mu+\tau_\rho\nabla_\mu\xi^\rho\, ,\nn\\
L_\xi A_\mu&=&\xi^\rho\nabla_\rho A_\mu+A_\rho\nabla_\mu\xi^\rho\, ,\qquad L_\xi\varphi=\xi^\rho\partial_\rho\varphi\, ,\nn\\
L_\xi b_{\mu\nu}&=&\xi^\rho h_{\rho\mu\nu}+2\partial_{[\mu}\zeta^{(\xi)}_{\nu]}\, ,\qquad \zeta^{(\xi)}_\nu=\xi^\rho b_{\rho\nu}\, .
\label{LieDerivatives}
\eea
The last line is the decomposition of the Lie derivative of the two-form into a $b$-gauge covariant diffeomorphism, $\xi^\rho h_{\rho\mu\nu}$, and a $b$-gauge transformation with field-dependent parameter $\zeta^{(\xi)}_\nu$. Denoting by $\Psi$ the matter fields and by $E_\Psi=\delta S_{\rm matter}/\delta\Psi$ their equations of motion, and taking $\xi^\mu$ of compact support so that no boundary terms arise, the variation of the matter action reads
\bea
0&=&\delta_\xi S_{\rm matter}\nn\\
&=&-\int d^{D}x\,\Omega_{c}e^{-2\varphi}\Big(\xi^{\lambda}X_{\lambda}+\Theta^{\rho}{}_{\lambda}\nabla_{\rho}\xi^{\lambda}\nn\\
&&\qquad+2J^{\mu\nu}\partial_{\mu}\zeta^{(\xi)}_{\nu}\Big)+\int d^{D}x\,E_{\Psi}L_{\xi}\Psi \, ,
\label{CollectedVariation}
\eea
where
\bea
\Theta^{\rho}{}_{\lambda}=2\cT^{\rho\sigma}h_{\sigma\lambda}+\cT^{\rho}\tau_{\lambda}+J^{\rho}A_{\lambda} \, ,
\label{ThetaDef}
\eea
and
\bea
X_{\lambda} & = & \cT^{\rho\sigma}\nabla_{\lambda}h_{\rho\sigma}+\cT^{\rho}\nabla_{\lambda}\tau_{\rho}+J^{\mu}\nabla_{\lambda}A_{\mu} \nn\\
&& +J^{\mu\nu}h_{\lambda\mu\nu}+\sigma\,\partial_{\lambda}\varphi \, .
\label{XDef}
\eea
In order to turn (\ref{CollectedVariation}) into a local identity we need three ingredients, whose details are collected in Appendix~\ref{app:noether}. First, the integration by parts of the $\Theta$ term uses the trace identity (\ref{TraceGamma}), which allows divergences to be written as total derivatives, Eq.~(\ref{AppDivergence}), even though $\Gamma$ is not metric compatible. Second, the $b$-gauge invariance of the matter action, $\delta_\zeta b_{\mu\nu}=2\partial_{[\mu}\zeta_{\nu]}$, gives the Ward identity
\bea
2\,\partial_\mu\big(\Omega_ce^{-2\varphi}J^{\mu\nu}\big)=-E_\Psi\frac{\delta_\zeta\Psi}{\delta\zeta_\nu}\, ,
\label{WardJ}
\eea
whose right-hand side vanishes identically when the matter fields are inert under $b$-gauge transformations, and on shell otherwise. Third, for tensorial matter fields $L_\xi\Psi$ contains derivatives of $\xi^\mu$, so that after integration by parts $\int d^Dx\,E_\Psi L_\xi\Psi=\int d^Dx\,\xi^\lambda\mathfrak E_\lambda$, where $\mathfrak E_\lambda$ is linear in $E_\Psi$ and its first derivatives and is given in (\ref{EfrakGeneral}). The off-shell Noether identity then reads
\bea
&&\Omega_c\Big[\nabla_{\rho}\big(e^{-2\varphi}\Theta^{\rho}{}_{\lambda}\big)-e^{-2\varphi}X_{\lambda}\Big]
\nn\\
&&\qquad+2b_{\lambda\nu}\partial_\mu\big(\Omega_ce^{-2\varphi}J^{\mu\nu}\big) = -\mathfrak E_\lambda \, ,
\label{MatterOffShell}
\eea
and holds for arbitrary configurations of the geometric and matter fields. The gauge-dependent $b_{\lambda\nu}$ appears only multiplied by the Ward identity (\ref{WardJ}), while $\Theta^\rho{}_\lambda$ and $X_\lambda$ depend on $b_{\mu\nu}$ only through $h_{\lambda\mu\nu}$. On the matter shell, $E_\Psi=0$, both $\mathfrak E_\lambda$ and the right-hand side of (\ref{WardJ}) vanish and we obtain the Noether conservation law for Carrollian matter
\bea
\nabla_{\rho}\big(e^{-2\varphi}\Theta^{\rho}{}_{\lambda}\big) = e^{-2\varphi}X_{\lambda} \, ,
\label{MatterConservation}
\eea
which is $b$-gauge invariant and has the same form as the gravitational identity (\ref{BianchiIdentity}). The same law follows, without using $E_\Psi=0$, from (\ref{BianchiIdentity}) and the gravitational field equations (\ref{FieldEquations}), which identify $\mathfrak G^\rho{}_\lambda$ with $\Theta^\rho{}_\lambda$ and the right-hand side of (\ref{BianchiIdentity}) with $e^{-2\varphi}X_\lambda$.

This conservation relation is implied by the equations of motion and it is not enough to determine the evolution of the Carrollian matter currents separately. In the next section we study the dynamics of the matter sector with an effective kinetic approach, which determines the evolution of the individual sources.

\section{Kinetic theory of Carrollian matter}
\label{subsec:phasespace}

\subsection{Liouville flow and Boltzmann equation}
\label{subsec:boltzmann}

In the previous section we constructed the equations of motion of the bosonic Carrollian supergravity in the presence of matter fields. It is natural to inspect the form of the energy-momentum tensor and the other matter currents when the matter is statistical, such as a fluid. We start with a manifold with coordinates $x^{\mu}$, $\mu=0,\dots,9$, and, for each point $x$ on $M$, we introduce its tangent space $\mathbb{P}_{x}$, whose elements are parametrized by the momenta $p^\mu$. The phase space is therefore the tangent bundle $(x,\mathbb{P}_x)$. From this point of view, the momentum coordinates are independent of the position coordinates and hence
\bea
\frac{\partial p^{\nu}}{\partial x^{\mu}}=0 \, .
\label{IndepGR}
\eea
This condition holds in an off-shell formulation of kinetic theory, which is the scenario that we will deal with: the ten components of $p^\mu$ are treated as independent fibre coordinates, and a mass-shell condition can be imposed afterwards since the geodesic flow constructed below preserves $\hat g_{\mu\nu}p^\mu p^\nu$. For relativistic kinetic theory see \cite{Kinetic1}-\cite{Kinetic3}.

Let us observe that coordinate transformations on $M$ induce transformations in the fibers. Therefore, the infinitesimal diffeomorphisms of a phase-space scalar $v$ can be written as
\bea
\delta_{\xi} v
=
L_{\xi}v
+
p^{\rho}
\frac{\partial \xi^{\sigma}(x)}{\partial x^{\rho}}
\frac{\partial v}{\partial p^{\sigma}} \, ,
\label{ediffeos}
\eea
where $L_{\xi}$ is the usual Lie derivative,
\bea
L_{\xi}v
=
\xi^{\sigma}
\frac{\partial v}{\partial x^{\sigma}} \, ,
\eea
with $\xi^\mu=\xi^\mu(x)$ an infinitesimal parameter characterizing the transformation. This expression can be extended to tensors by taking the usual Lie derivative on the spacetime indices. For example, for a $(1,1)$ tensor one obtains \cite{EN1}
\bea
\delta_{\xi}v_{\mu}{}^{\nu}
&=&
\xi^{\sigma}
\frac{\partial v_{\mu}{}^{\nu}}{\partial x^{\sigma}}
+
\frac{\partial \xi^{\rho}}{\partial x^{\mu}}
v_{\rho}{}^{\nu}
-
\frac{\partial \xi^{\nu}}{\partial x^{\rho}}
v_{\mu}{}^{\rho}
\nn \\
&&
+
p^{\rho}
\frac{\partial \xi^{\sigma}(x)}{\partial x^{\rho}}
\frac{\partial v_{\mu}{}^{\nu}}{\partial p^{\sigma}} \, .
\label{infdiftensor}
\eea

We define the covariant derivative on phase space through the Liouville operator $D_\mu$. Since $(x^\mu,p^\mu)$ are taken as coordinates on phase space, the Liouville operator acting on an arbitrary tensor takes the form
\bea
D_{\mu}A^{\rho\lambda}(x,p)
=
\nabla_{\mu}A^{\rho\lambda}(x,p)
-
\Gamma^{\sigma}_{\mu\nu}p^{\nu}
\frac{\partial A^{\rho\lambda}(x,p)}{\partial p^{\sigma}} \, ,
\label{LiouvilleoperatorGR}
\eea
where $\nabla_\mu$ is the spacetime covariant derivative constructed from the Carrollian connection $\Gamma^\rho_{\mu\nu}$ of Eq.~(\ref{Connection}).

We consider that the particles move freely in the parent geometry, i.e. on geodesics of $\hat g_{\mu\nu}$, and in consequence the relevant connection is the full expansion (\ref{GammaExpansion}). Its $\mathcal{O}(w^{\pm2})$ pieces transform as tensors, so with respect to the Carrollian connection they act as forces. They take a simple form (Appendix~\ref{app:moments}):
\bea
\hat\Gamma^{(2)\rho}_{\mu\nu}=\tau^\rho K_{\mu\nu}\, ,
\qquad
K_{\mu\nu}\equiv\tfrac12\mathcal L_\tau h_{\mu\nu}\, ,
\qquad
\tau^\mu K_{\mu\nu}=0\, ,
\nn\\
\hat\Gamma^{(-2)\rho}_{\mu\nu}\tau^\mu\tau^\nu=-\mathfrak a^\rho\, ,
\qquad
\mathfrak a^\rho\equiv h^{\rho\sigma}\tau^\mu\big(\partial_\mu\tau_\sigma-\partial_\sigma\tau_\mu\big)\, ,
\label{TensorialPieces}
\eea
so that $w^2\hat\Gamma^{(2)}$ carries the extrinsic curvature $K_{\mu\nu}$ of the constant-time slices and $w^{-2}\hat\Gamma^{(-2)}$ the acceleration $\mathfrak a^\rho$ of the clock field. Both pieces are traceless, $\hat\Gamma^{(\pm2)\rho}_{\rho\mu}=0$, in agreement with (\ref{TraceGamma}) and $\sqrt{-\hat g}=w^{-1}\Omega_c$. The free motion of particles in phase space is generated by the Liouville vector field
\bea
X&=&p^\mu\partial_\mu-\Gamma^{\sigma}_{\mu\nu}p^\mu p^\nu\,\partial_{p^\sigma}+F^\sigma\partial_{p^\sigma}\, ,
\nn\\
X(f)&=&p^\mu D_\mu f+F^\sigma\partial_{p^\sigma}f\, ,
\nn\\
F^\sigma&=&-w^2\,\tau^\sigma K_{\mu\nu}p^\mu p^\nu-w^{-2}\,\hat\Gamma^{(-2)\sigma}_{\mu\nu}p^\mu p^\nu\, .
\label{LiouvilleField}
\eea
The first term of $F^\sigma$ can be interpreted as the redshift of the momentum component along $\tau^\mu$, which is produced by the expansion of the spatial metric. It is not suppressed in the limit: for matter with pressure the spatial momenta are of order $w^{-1}$ times the momentum along $\tau^\mu$ (Sec.~\ref{subsec:kinetic-vs-noether}), and $w^2K_{\mu\nu}p^\mu p^\nu$ is then of the same order as the other terms of $X$. It vanishes for particles at rest, whose momentum is along $\tau^\mu$. The second term of $F^\sigma$ vanishes on the homogeneous backgrounds of Sec.~\ref{sec:ansatz}. For a phase-space volume element $\rho(x)\,d^{10}x\,d^{10}p$, the divergence of $X$ is
\bea
{\rm div}_\rho X
&=&\frac{1}{\rho}\Big[\partial_\mu\big(\rho\,p^\mu\big)
-\partial_{p^\sigma}\big(\rho\,\Gamma^\sigma_{\mu\nu}p^\mu p^\nu\big)+\partial_{p^\sigma}\big(\rho\,F^\sigma\big)\Big]
\nn\\
&=&p^\mu\Big(\partial_\mu\ln\rho-2\Gamma^\sigma_{\sigma\mu}\Big)\, ,
\label{divX}
\eea
since $\partial_{p^\sigma}F^\sigma=0$ by $\tau^\mu K_{\mu\nu}=0$ and the tracelessness of $\hat\Gamma^{(-2)}$. For the coordinate-invariant measure $\rho_0=\Omega_c^2$, Eq.~(\ref{TraceGamma}) gives ${\rm div}_{\rho_0}X=0$: the Carrollian geodesic flow preserves $\Omega_c^2\,d^{10}x\,d^{10}p$, which is a Carrollian version of Liouville's theorem. However, the natural phase-space volume element for matter coupled through the measure $\Omega_c e^{-2\varphi}$ of (\ref{matter-action}) is
\bea
e^{-2\varphi}\Omega_c^2\,d^{10}p\,d^{10}x \, ,
\label{Volume}
\eea
and for $\rho=e^{-2\varphi}\Omega_c^2$ we find
\bea
{\rm div}_\rho X=-2\,p^\mu\partial_\mu\varphi\, .
\label{divXdilaton}
\eea
Therefore the covariance of the measure (\ref{Volume}) does not imply its invariance under the Liouville flow.

The Boltzmann equation states that the number of particles in a phase-space cell, $dN=f\,\rho\,d^{10}x\,d^{10}p$, changes only through collisions. Transporting this cell along $X$ (see Appendix~\ref{app:moments}), Eq.~(\ref{divXdilaton}) gives the Carrollian Boltzmann equation for the one-particle distribution function (1pdf) $f=f[x,p]$, a scalar on phase space,
\bea
p^{\mu}\mathcal D_{\mu}f+F^\sigma\frac{\partial f}{\partial p^\sigma}=C[f] \, ,
\nn\\
\mathcal D_\mu=D_\mu-\mathcal U_\mu\, ,
\qquad
\mathcal U_\mu=2\,\partial_\mu\varphi\, .
\label{boltzmanneq}
\eea
The dilaton contribution $\mathcal U_\mu$ is therefore fixed, coefficient included, by the dilaton weight of the measure: it is minus the phase-space divergence of the Liouville field. It is the Carrollian counterpart of the generalized dilaton contribution $\mathcal U_M=2\partial_M d$ of the Boltzmann equation in Double Field Theory \cite{EN1}, whose measure is weighted by $e^{-2d}$. Equivalently, since
\bea
p^\mu\mathcal D_\mu f=e^{2\varphi}\,p^\mu D_\mu\big(e^{-2\varphi}f\big)\, ,
\label{Rescaledf}
\eea
and $F^\sigma$ does not act on $x$-dependent factors, the function $e^{-2\varphi}f$ obeys the Boltzmann equation without dilaton term with respect to the Liouville-invariant measure $\Omega_c^2\,d^{10}x\,d^{10}p$. The right-hand side of (\ref{boltzmanneq}) is the collision term, which accounts for non-gravitational interactions between the particles. In an equilibrium state, the distribution function takes its equilibrium form $f=f_{\rm eq}$ and the collision term vanishes,
\bea
C[f_{\rm eq}]=0 \, .
\eea

To obtain the moment equations, we multiply (\ref{boltzmanneq}) by $\rho\,\Psi$, with $\Psi(x,p)$ a phase-space function, and integrate over the fibre. The momentum-space boundary term vanishes for distributions that decay at large momenta, and $\partial_\mu$ commutes with the fibre integral because of (\ref{IndepGR}). This gives the transfer equation
\bea
\partial_\mu\!\int\Psi\,p^\mu f\,\rho\,d^{10}p
-\int f\,X(\Psi)\,\rho\,d^{10}p
\nn\\
=\int\Psi\,C[f]\,\rho\,d^{10}p\, .
\label{transfer}
\eea
We define the second-rank moment and the particle-number current
\bea
T^{\mu\nu}(x)
=
\int p^\mu p^\nu f[x,p]\,
\Omega_c\,d^{10}p \, , \\
N^\mu(x)
=
\int p^\mu f[x,p]\,
\Omega_c\,d^{10}p \, .
\label{moments}
\eea
For $\Psi=1$ and $\Psi=p^\nu$, the trace identity (\ref{TraceGamma}) turns the left-hand side of (\ref{transfer}) into a covariant divergence (Appendix~\ref{app:moments}). For $\Psi=p^\nu$ the force contributes $X(p^\nu)\supset F^\nu$. Assuming that collisions conserve particle number and momentum, we obtain the weighted conservation laws
\bea
&&\nabla_\mu\left(e^{-2\varphi}T^{\mu\nu}\right)
\nn\\
&&\quad+e^{-2\varphi}\Big(w^2\,\tau^\nu K_{\mu\lambda}+w^{-2}\,\hat\Gamma^{(-2)\nu}_{\mu\lambda}\Big)T^{\mu\lambda}=0 \, ,
\label{EMconservationup}
\eea
\bea
\nabla_\mu\left(e^{-2\varphi}N^\mu\right)=0 \, .
\label{Currentconservation}
\eea
Interestingly enough, these laws follow from (\ref{boltzmanneq}) and they would not follow from the transport equation without the dilaton term $\mathcal U_\mu$. Eq.~(\ref{EMconservationup}) is $\hat\nabla_\mu(e^{-2\varphi}T^{\mu\nu})=0$ written with the Carrollian connection: the second term, which comes from the force $F^\sigma$, carries the pressure work, and keeping it is necessary for (\ref{EMconservationup}) to be the Carrollian limit of the relativistic moment equation. The current law (\ref{Currentconservation}) involves only the trace of the connection and is not affected by $F^\sigma$. We identify the kinetic moment $T^{\mu\nu}$ with the variational source $T^{\mu\nu}$ of (\ref{Sources-beginning}). The normalization of (\ref{Sources-beginning}) makes this identification consistent: the dilaton weight $e^{-2\varphi}$ of the matter coupling (\ref{matter-action}) appears in the measure (\ref{Volume}) and in the conservation law (\ref{EMconservationup}), but not in the sources themselves.

In this work we do not integrate an explicit distribution function. Instead, we propose the form of the moments as the outcome of the phase-space integration, and we fix it by requiring agreement with the Carrollian limit of a relativistic perfect fluid. The construction of distribution functions that realize these moments, together with a microscopic action whose variation reproduces them, is left for future work; see \cite{Chabirand} for a kinetic theory of Carrollian fluids built from microscopic degrees of freedom. The particle-number current $N^\mu$ is a different object from the clock source $T^\mu$ of (\ref{Sources-3}): the former counts particles, the latter is the response to the clock form and carries the energy. For the Carrollian limit of a perfect fluid their relation is fixed in Sec.~\ref{sec:ansatz}.

\subsection{Timelike Carrollian fluid: upper-index representation}
\label{subsec:timelike}

We take the matter to be the Carrollian limit of a relativistic perfect fluid with timelike velocity, and we first write its response in terms of the upper-index sources, identifying the upper-index moment with the limit of its energy-momentum tensor,
\bea
\hat T^{\mu\nu}=(\hat\rho+\hat p)\hat u^\mu\hat u^\nu+\hat p\,\hat g^{\mu\nu}\, ,
\qquad
\hat g_{\mu\nu}\hat u^\mu\hat u^\nu=-1\, ,
\label{RelFluidTimelike}
\eea
in agreement with the small speed of light expansion of \cite{Eff5}. The relativistic matter action reads
\bea
\int d^{10}x\sqrt{-\hat g}\,e^{-2\hat\phi}\hat L=w^{-2}\int d^{10}x\,\Omega_c e^{-2\varphi}\hat L\, ,
\label{MeasureScaling}
\eea
since $\sqrt{-\hat g}=w^{-1}\Omega_c$ and $e^{-2\hat\phi}=w^{-1}e^{-2\varphi}$, so the definitions (\ref{Sources-beginning}) and (\ref{Sources-3}) give
\bea
T^{\mu\nu}=w^{-2}\hat T^{\mu\nu}\, ,
\qquad
T^{\mu}=w^{-4}\hat T^{\mu\sigma}\tau_\sigma\, ,
\label{LimitUp}
\eea
at leading order. The normalization in (\ref{RelFluidTimelike}) fixes $\hat u^\mu=w\,\tau^\mu+w^{-1}u_{(2)}^\mu$ with $\tau_\mu u_{(2)}^\mu=0$, where $u_{(2)}^\mu$ is a spatial correction to the rest-frame velocity, the Carrollian analogue of the expansion of the velocity in \cite{Eff5}. With $\hat g^{\mu\nu}=h^{\mu\nu}-w^2\tau^\mu\tau^\nu$ we find
\bea
T^{\mu\nu}&=&\hat\rho\,\tau^\mu\tau^\nu+\frac{\hat p}{w^2}\,h^{\mu\nu}+\frac{2(\hat\rho+\hat p)}{w^2}\,\tau^{(\mu}u_{(2)}^{\nu)}\, ,
\nn\\
T^{\mu}&=&\frac{\hat\rho}{w^2}\,\tau^\mu\, .
\label{EMup}
\eea
Both the spatial stress and the clock response remain finite if the energy density and the pressure scale in the same way,
\bea
\hat\rho=w^2\rho\, ,
\qquad
\hat p=w^2p \, ,
\label{FluidScaling}
\eea
which is the choice made in \cite{Eff5}, where the energy density and the pressure of the parent fluid are taken of the same order in the small $c$ expansion. In terms of the finite variables,
\bea
T^{\mu\nu}&=&w^2\rho\,\tau^\mu\tau^\nu+p\,h^{\mu\nu}+2\,\tau^{(\mu}\chi^{\nu)}\, ,
\nn\\
T^{\mu}&=&\rho\,\tau^\mu\, ,
\qquad
\chi^\mu\equiv(\rho+p)\,u_{(2)}^\mu\, .
\label{EMupFinite}
\eea
From the previous expressions three consequences follow. First, the energy density of the Carrollian fluid is carried by the clock response, $T^\mu=\rho\,\tau^\mu$. This has no spatial component, in agreement with the Carroll boost Ward identity, which forces the energy flux to vanish \cite{Eff5}. Second, the coefficient of $\tau^\mu\tau^\nu$ in $T^{\mu\nu}$ does not enter through the variation of $h_{\mu\nu}$, since the constitutive relations imply $\tau^\mu\tau^\nu\delta h_{\mu\nu}=0$. For a general Carrollian matter action, which is not the limit of a relativistic action written through $\hat g_{\mu\nu}$, nothing relates this coefficient to the other sources: it drops out of the field equations, and the clock source $T^\mu$ is an independent function. This is the situation described in \cite{Eff5}, where the response to $h_{\mu\nu}$ is defined only up to a term proportional to $v^\mu v^\nu$. For an action that depends on the geometry only through $\hat g_{\mu\nu}=h_{\mu\nu}-w^{-2}\tau_\mu\tau_\nu$, a variation of $\tau_\mu$ at fixed $h_{\mu\nu}$ is a variation of $\hat g_{\mu\nu}$ by $-2w^{-2}\tau_{(\mu}\delta\tau_{\nu)}$, so that $\delta S/\delta\tau_\mu=-2w^{-2}\tau_\nu\,\delta S/\delta h_{\mu\nu}$ and, by (\ref{Sources-beginning}) and (\ref{Sources-3}),
\bea
T^\mu=w^{-2}\,T^{\mu\nu}\tau_\nu\, ,
\label{ClockFromStress}
\eea
exactly. The clock response and the $\tau\tau$ component of the response to $h_{\mu\nu}$ are therefore the same relativistic quantity, $\hat T^{\mu\nu}\tau_\mu\tau_\nu$. The coefficient $w^2\rho$ in (\ref{EMupFinite}), although divergent, is thus fixed by the clock source, and the information it carries enters the field equations through $T^\mu$, i.e. through the variation of $\tau_\mu$. In particular, the $\tau\tau$ component of the kinetic moment (\ref{moments}),
\bea
\varepsilon\equiv\tau_\mu\tau_\nu T^{\mu\nu}=w^2\,\tau_\mu T^\mu=w^2\rho\, ,
\label{KineticTauTau}
\eea
is fixed by the energy density, and the conservation law (\ref{EMconservationup}) of the kinetic moment constrains $\rho$. We return to the consequences of this in Sec.~\ref{subsec:kinetic-vs-noether}. The physical content of (\ref{EMupFinite}) is the pressure $p$, the momentum density $\chi^\mu$ and the energy density $\rho$. Third, since $\hat p/\hat\rho=p/\rho$, the equation of state of the parent fluid survives the Carrollian limit.

The momentum density $\chi^\mu$, with $\tau_\mu\chi^\mu=0$, is the Carrollian counterpart of the term $2\chi^{(\mu}v^{\nu)}$ in the timelike fluid of \cite{Eff5}, where it arises as a Lagrange multiplier; it is not fixed by the thermodynamics of the parent fluid, and it vanishes for the homogeneous isotropic matter of Sec.~\ref{sec:ansatz}. In the lower-index representation of Sec.~\ref{subsec:lowerrep} the momentum density is carried instead by the spatial part of the lower clock source, $h^{\sigma\mu}T_\mu=\chi^\sigma$.

\subsection{Lower-index representation and equivalence}
\label{subsec:lowerrep}

The relativistic fluid action depends on a single metric, and the Carrollian constitutive relations allow it to be written either through $\hat g_{\mu\nu}=h_{\mu\nu}-w^{-2}\tau_\mu\tau_\nu$, as in Sec.~\ref{subsec:timelike}, or through $\hat g^{\mu\nu}=h^{\mu\nu}-w^2\tau^\mu\tau^\nu$. In the second case the action is a functional of $(\tau^\mu,h^{\mu\nu})$, the upper-index sources vanish, and the definitions (\ref{Sources-2}) and (\ref{Sources-4}) give, with (\ref{MeasureScaling}),
\bea
T_{\mu\nu}=w^{-2}\hat T_{\mu\nu}\, ,
\qquad
T_{\nu}=-\hat T_{\mu\nu}\tau^\mu\, ,
\label{LowerFromRelativistic}
\eea
where $\hat T_{\mu\nu}=\hat g_{\mu\alpha}\hat g_{\nu\beta}\hat T^{\alpha\beta}$. For the timelike fluid (\ref{RelFluidTimelike}), lowering the velocity gives $\hat u_\mu=w^{-1}(-\tau_\mu+u_{(2)\mu})$, with $u_{(2)\mu}=h_{\mu\nu}u_{(2)}^\nu$, and with the scaling (\ref{FluidScaling}) we obtain
\bea
T_{\mu\nu}&=&p\,h_{\mu\nu}+\frac{1}{w^2}\Big(\rho\,\tau_\mu\tau_\nu-2\tau_{(\mu}\chi_{\nu)}
\nn\\
&&+(\rho+p)\,u_{(2)\mu}u_{(2)\nu}\Big)\, ,
\nn\\
T_\mu&=&-\rho\,\tau_\mu+\chi_\mu\, ,
\qquad
\chi_\mu\equiv h_{\mu\nu}\chi^\nu\, ,
\label{EMdownTimelike}
\eea
the second relation being exact. The analogue of (\ref{ClockFromStress}) in this representation is $T_\mu=-w^2\,T_{\mu\nu}\tau^\nu$, which follows in the same way from $\delta\hat g^{\mu\nu}=-2w^2\tau^{(\mu}\delta\tau^{\nu)}$ at fixed $h^{\mu\nu}$. In this representation the energy density is carried by the time component of the lower clock source, $\tau^\mu T_\mu=-\rho$, the momentum density by its spatial part, and the pressure by the response to $h^{\mu\nu}$. The $\mathcal O(w^{-2})$ terms of $T_{\mu\nu}$ drop out of the field equations in the limit.

Inserting (\ref{EMupFinite}) with vanishing lower-index sources, or (\ref{EMdownTimelike}) with vanishing upper-index sources, into (\ref{EffectiveT2}) and (\ref{EffectiveT1}) gives in both cases
\bea
\cT^{\rho\sigma}=-\frac12\,p\,h^{\rho\sigma}-\tau^{(\rho}\chi^{\sigma)}\, ,
\qquad
\cT^{\rho}=\rho\,\tau^\rho\, ,
\label{EffectiveEquivalence}
\eea
up to the unprobed $\tau^\rho\tau^\sigma$ component of $\cT^{\rho\sigma}$ and terms that vanish as $w\to\infty$. The two representations therefore lead to the same field equations. We label each representation by the index position of its non-vanishing sources; in both cases the independent geometric variables are $\tau_\mu$ and $h_{\mu\nu}$, while $\tau^\mu$ and $h^{\mu\nu}$ are the functions of them fixed by the constitutive relations (\ref{CR1})--(\ref{CR3}). The representations differ only in which of these fields are used to write $L_{\rm matter}$: the upper-index sources $T^{\mu\nu}$, $T^\mu$ are the responses to $h_{\mu\nu}$, $\tau_\mu$, and the lower-index sources $T_{\mu\nu}$, $T_\mu$ the responses to $h^{\mu\nu}$, $\tau^\mu$. This is an instance of the general statement of Sec.~\ref{sec:matter}: since $\delta\tau^\mu$ and $\delta h^{\mu\nu}$ are fixed by $\delta\tau_\mu$ and $\delta h_{\mu\nu}$ through (\ref{ConstrainedVariations}), the variation of the same action computed in either set of fields yields the same effective sources. More generally, one may write a fraction of the action in each set of fields, which distributes the response between the upper- and lower-index sources without changing (\ref{EffectiveEquivalence}). What cannot be done is to attribute the full fluid to both sectors at the same time: this would count the energy density and the pressure twice.

In consequence the choice of representation is a convention. In the rest of this work we use the upper-index one (\ref{EMupFinite}), since in this representation the sources coincide with the kinetic moments (\ref{moments}) of the tangent-bundle construction. The evolution of the energy density follows in any case from the Noether conservation law (\ref{MatterConservation}), which depends only on the effective sources and is therefore the same in both representations; its cosmological form is the continuity equation derived in Sec.~\ref{subsec:cons-laws}. The relation between this law and the kinetic law (\ref{EMconservationup}) is discussed in Sec.~\ref{subsec:kinetic-vs-noether}. The second Carrollian fluid of \cite{Eff5}, with spacelike velocity, admits the same two representations; it is treated in Appendix~\ref{app:spacelike}.

Because the Carrollian spatial metric is degenerate, the tensors $T^{\mu\nu}$ and $T_{\mu\nu}$ of the two representations are not related by ordinary index raising and lowering with $h_{\mu\nu}$ and $h^{\mu\nu}$: the energy density sits in $T^\mu$ in one case and in $T_\mu$ in the other, and only the effective combinations (\ref{EffectiveT2}) and (\ref{EffectiveT1}) carry representation-independent information.

\section{Homogeneous cosmology}
\label{sec:ansatz}

\subsection{Bianchi I ansatz and non-metricity}
\label{sec:nonmetricity}

We start considering a spatially homogeneous configuration. A homogeneous time-dependent spatial two-form is not compatible with $SO(9)$ isotropy of the spatial equations. Indeed, with $M_{ij}=\dot b_{ij}=-M_{ji}$, the two-form contributes to the spatial equations through $M_{ik}M_{jk}$, and isotropy would require $M_{ik}M_{jk}\propto\delta_{ij}$. In odd spatial dimension $\det M=0$, so $MM^T$ has a vanishing eigenvalue and the proportionality forces $M=0$. For the same reason, an isotropic antisymmetric source $J^{ij}$ must vanish, and isotropy also sets to zero any homogeneous spatial vector, in particular the momentum density $\chi^i$ of (\ref{EMupFinite}). Retaining the Kalb--Ramond dynamics therefore requires a homogeneous but anisotropic ansatz, as in the relativistic $O(d,d)$-covariant treatments of string cosmology with non-trivial Kalb--Ramond backgrounds \cite{SC3,Others3}, and we take the Bianchi I form. For the one-form clock and vector,
\bea
\tau_{\mu} & = & (\tau_{0},\tau_{i}) = (N(t),0) \, ,
\label{parametrization1form} \\
\tau^{\mu} & = & (\tau^{0},\tau^{i}) = (N^{-1}(t),0) \, ,
\label{parametrizationvector}
\eea
and for the spatial metric,
\begin{equation}
	h_{\mu \nu} =
	\left(
	\begin{matrix}
		0 & 0 \\
		0 & G_{ij}(t)
	\end{matrix}
	\right) \, ,
	\qquad
	h^{\mu \nu} =
	\left(
	\begin{matrix}
		0 & 0 \\
		0 & G^{ij}(t)
	\end{matrix}
	\right) \, ,
	\label{parametrizationh}
\end{equation}
with $G^{ij}G_{jk}=\delta^i_k$. These parametrizations satisfy the constitutive relations (\ref{CR1})--(\ref{CR3}), and the lapse function $N(t)$ remains unconstrained. For the remaining fields we take
\begin{equation}
	b_{\mu \nu} =
	\left(
	\begin{matrix}
		0 & 0 \\
		0 & b_{ij}(t)
	\end{matrix}
	\right) \, ,
	\label{parametrizationb}
\end{equation}
\begin{equation}
	A_{\mu}= (0,A_{i}(t)) \, ,
	\qquad
	\varphi = \varphi(t) \, .
\end{equation}
The spatially flat FLRW case corresponds to $G_{ij}=a^2(t)\delta_{ij}$. We also define the shifted dilaton and the two-form kinetic term
\bea
\bar\varphi&=&2\varphi-\ln\sqrt{\det G}\, ,
\nn\\
\mathcal B&=&-\frac14{\rm tr}\big(G^{-1}\dot bG^{-1}\dot b\big)=\frac14G^{ik}G^{jl}\dot b_{ij}\dot b_{kl}\, ,
\label{CosmoDefinitions}
\eea
and, for the FLRW case,
\bea
H & = & \frac{\dot a}{a}\, ,\qquad q=\frac{\dot N}{N}\, ,\qquad \beta=\ln a\, , \nn \\
\bar\varphi & = & 2\varphi-9\beta\, ,\qquad
\mathcal B = \frac{1}{4a^4}\delta^{ij}\delta^{kl}\dot b_{ik}\dot b_{jl}\, .
\label{FLRWDefinitions}
\eea

The non-vanishing components of the $\mathcal{O}(1)$ Carrollian affine connection \eqref{Connection} are
\bea
\label{Connection1}
\Gamma_{00}^{0} & = & \frac{\dot N}{N} \, ,
\\
\Gamma_{0j}^{k} & = & \frac12G^{kl}\dot G_{lj} \, ,
\label{Connection2}
\eea
which reduce to $\Gamma^0_{00}=q$ and $\Gamma^k_{0j}=H\delta^k_j$ in the FLRW case, and coincide with the corresponding components of the relativistic connection. The remaining relativistic component, $\Gamma^0_{ij}=\dot G_{ij}/(2N^2)$, is absent from $\Gamma^\rho_{\mu\nu}$: it is carried by the tensorial piece $\hat\Gamma^{(2)0}_{ij}$, which enters the Carrollian action through $\hat R^{(2)}_{\epsilon\nu}$.

On the Bianchi I ansatz we obtain the following Carrollian non-metricity relations
\bea
\label{NonMetricityCosmo}
\nabla_\mu\tau_\nu&=&0\,,\\
\nabla_i\tau^k&=&\frac{1}{2N}G^{kl}\dot G_{li}\,,\\
\nabla_ih_{0j}&=&-\frac12\dot G_{ij}\,,\\
\nabla_\mu h^{\nu\rho}&=&0\,,
\eea
which for $G_{ij}=a^2\delta_{ij}$ become $\nabla_i\tau^k=(H/N)\delta_i^k$ and $\nabla_ih_{0j}=-Ha^2\delta_{ij}$.

On this background $\hat g_{\mu\nu}$ is a Bianchi I metric with lapse $N/w$. Its Levi-Civita connection is exactly $w^2\hat\Gamma^{(2)}+\Gamma$, with $\hat\Gamma^{(-2)}=0$, so the relativistic compatibility holds exactly. The two non-vanishing non-metricities carry the extrinsic curvature $\tfrac12\mathcal L_\tau h_{ij}=\dot G_{ij}/(2N)$, which the limit moves from $\Gamma^0_{ij}$ into $\hat\Gamma^{(2)0}_{ij}$.

The previous results are relevant for the present construction in three ways. First, they show that the cosmological configuration is consistent with the Carrollian geometry inherited from the relativistic theory. Second, the kinetic conservation law of Sec.~\ref{subsec:kinetic-vs-noether} is built with the non-metric derivative $\nabla$, whose components on this background are (\ref{Connection1})--(\ref{Connection2}). Since $\Gamma^0_{ij}=0$, the pressure work enters it only through the force term of the Liouville field, which carries the extrinsic curvature $\dot G_{ij}/(2N)$, Eq.~(\ref{TensorialPieces}). Third, since $\nabla_\mu h_{\nu\rho}$ and $\nabla_\mu\tau^\nu$ are proportional to $\dot G_{ij}$, the Carrollian compatibility conditions $\nabla_\mu h_{\nu\rho}=\nabla_\mu\tau^\nu=0$ hold only for a static spatial metric ($H=0$ in the FLRW case). Imposing them on an expanding background would contradict the non-metricities (\ref{NonMetricityGeneral}) fixed by the relativistic compatibility. This is why these conditions are not imposed in this work.

\subsection{Reduced action and its $O(9,9)$ form}
\label{subsec:reduced-action}

On the Bianchi I ansatz, all terms of the expansion of the relativistic Lagrangian that diverge as $w\to\infty$ vanish, as do the $\mathcal{O}(w^{-2})$ and $\mathcal{O}(w^{-4})$ terms, and the expansion truncates at $\mathcal{O}(w^0)$; the computation is given in Appendix~\ref{app:truncation}. The Carrollian action (\ref{LagrangianFull}) therefore coincides with the relativistic NS--NS action evaluated on $\hat g_{\mu\nu}={\rm diag}(-N^2/w^2,G_{ij})$, $\hat B_{ij}=b_{ij}$ and $\hat\phi=\tfrac12\ln w+\varphi$, for any value of $w$. Moreover, since $\nabla_\mu\tau_\nu=0$, Eq.~(\ref{NonMetricityCosmo}), and the fields depend only on $t$, $f_{\mu\nu\rho}=0$ and $h_{0ij}=\dot b_{ij}$. Hence $A_i$ does not contribute to the homogeneous action, provided that $L_{\rm matter}$ does not depend explicitly on $A_i$.

In this context, the full action (\ref{LagrangianFull}) including matter reduces, up to the total derivative $\tfrac{d}{dt}\big(e^{-\bar\varphi}N^{-1}{\rm tr}\,G^{-1}\dot G\big)$, to
\bea
S_{\rm red}&=&\int dt\,\bigg\{\frac{e^{-\bar\varphi}}{N}\Big[-\dot{\bar\varphi}^{\,2}+\frac14{\rm tr}\big(G^{-1}\dot GG^{-1}\dot G\big)+\mathcal B\Big]
\nn\\
&&\qquad\quad+L^{\rm red}_{\rm mat}\bigg\}\,.
\label{ReducedActionV}
\eea
In terms of the $O(9,9)$ generalized metric
\begin{equation}
	\mathcal M=\begin{pmatrix}G-bG^{-1}b&bG^{-1}\\-G^{-1}b&G^{-1}\end{pmatrix},
	\quad
	\eta=\begin{pmatrix}0&\mathds{1}\\\mathds{1}&0\end{pmatrix},
	\label{GeneralizedMetric}
\end{equation}
the gravitational part of (\ref{ReducedActionV}) takes the $O(9,9)$-covariant form (\ref{OddAction}) of Sec.~\ref{subsec:carrollian-duality}, and is therefore the Meissner--Veneziano minisuperspace action of relativistic string cosmology \cite{SC1}. For $G_{ij}=a^2\delta_{ij}$ it becomes
\bea
S_{\rm red}&=&\int dt\,\bigg\{\frac{a^9e^{-2\varphi}}{N}\Big[-72H^2+36H\dot\varphi-4\dot\varphi^2+\mathcal B\Big]
\nn\\
&&\qquad\quad+L^{\rm red}_{\rm mat}\bigg\}\,,
\label{ReducedKDefinitionV}
\eea
where a total derivative has been discarded, and the terms proportional to $q$ cancel.

\subsection{Bianchi I equations and consistency condition}
\label{subsec:constrained-cosmological-variation}

We denote by $S_{\rm mat}^{\rm red}$ the homogeneous matter action obtained after imposing the cosmological ansatz. We define the effective matter responses, evaluated in the unit-lapse gauge after variation,
\bea
\mathcal E_N=-e^{\bar\varphi}\frac{\partial S^{\rm red}_{\rm mat}}{\partial N},&&\qquad
\mathcal P^{ij}=2e^{\bar\varphi}\frac{\partial S^{\rm red}_{\rm mat}}{\partial G_{ij}}\Big|_{\varphi},
\nn\\
\bar\sigma=-e^{\bar\varphi}\frac{\partial S^{\rm red}_{\rm mat}}{\partial\varphi},&&\qquad
\mathcal J^{ij}=e^{\bar\varphi}\frac{\partial S^{\rm red}_{\rm mat}}{\partial b_{ij}}\, .
\label{BianchiResponses}
\eea
These quantities are effective responses of the complete reduced matter sector and are not additional matter fields. In terms of the sources (\ref{Sources-beginning})-(\ref{Sources-end}), $\bar\sigma=\sigma$ and $\mathcal J^{ij}=-J^{ij}$. Varying (\ref{ReducedActionV}) with respect to $N$, $\bar\varphi$ (at fixed $G_{ij}$), $G_{ij}$ (at fixed $\bar\varphi$) and $b_{ij}$, and setting $N=1$, we find
\bea
&&\dot{\bar\varphi}^{\,2}-\frac14{\rm tr}\big(G^{-1}\dot GG^{-1}\dot G\big)-\mathcal B
=\mathcal E_N\, ,
\label{BianchiLapse}\\
&&2\ddot{\bar\varphi}-\dot{\bar\varphi}^{\,2}-\frac14{\rm tr}\big(G^{-1}\dot GG^{-1}\dot G\big)-\mathcal B
\nn\\
&&\qquad=\frac12\bar\sigma\, ,
\label{BianchiDilaton}\\
&&\frac{d}{dt}\big(G^{-1}\dot G\big)-\dot{\bar\varphi}\,G^{-1}\dot G
-G^{-1}\dot bG^{-1}\dot b
\nn\\
&&\qquad=\mathcal P G-\frac12\bar\sigma\,\mathds{1}\, ,
\label{BianchiMetric}\\
&&\frac{d}{dt}\big(G^{-1}\dot bG^{-1}\big)-\dot{\bar\varphi}\,G^{-1}\dot bG^{-1}=2\mathcal J\, ,
\label{BianchiTwoForm}
\eea
where (\ref{BianchiMetric}) is a matrix equation for the mixed components, $(\mathcal PG)^i{}_j=\mathcal P^{ik}G_{kj}$. The term $-\tfrac12\bar\sigma\,\mathds{1}$ arises because $G_{ij}$ is varied at fixed $\bar\varphi$, whereas $\mathcal P^{ij}$ is defined at fixed $\varphi$.

The general invariance under diffeomorphisms in the cosmological action reduces to invariance under time reparametrizations $t\to t+\xi(t)$, with $\delta N=(\xi N)^{\boldsymbol{\cdot}}$ and $\delta X=\xi\dot X$ for $X=G_{ij},\varphi,b_{ij}$. If the reduced matter action is also invariant, with the matter fields on shell, the same identity holds for the matter responses. This is the cosmological form of the Noether conservation relation for Carrollian matter (\ref{MatterConservation}) described in Sec.~\ref{sec:matter}. In the unit-lapse gauge it reads
\bea
&&\dot{\mathcal E}_N-\dot{\bar\varphi}\,\mathcal E_N+\frac12\mathcal P^{ij}\dot G_{ij}
\nn\\
&&\qquad=\bar\sigma\,\dot\varphi-\mathcal J^{ij}\dot b_{ij}\, .
\label{BianchiConsistency}
\eea
The time derivative of (\ref{BianchiLapse}) is implied by (\ref{BianchiDilaton})--(\ref{BianchiTwoForm}) together with (\ref{BianchiConsistency}). For a given matter model, (\ref{BianchiConsistency}) is a general conservation condition on the matter responses.

\subsection{Isotropic limit}
\label{subsec:isotropic}

In the FLRW case $G_{ij}=a^2\delta_{ij}$, the traceless part of (\ref{BianchiMetric}) reads
\bea
&&a^{-4}\Big(\dot b\dot b-\frac19{\rm tr}(\dot b\dot b)\,\mathds{1}\Big)
\nn\\
&&\qquad=-\Big(\mathcal PG-\frac19{\rm tr}(\mathcal PG)\,\mathds{1}\Big)\, .
\label{TracelessFLRW}
\eea
Let us note that this equation is not visible in a variation with respect to the single scale factor $a$. For isotropic matter, $\mathcal P^{ij}\propto G^{ij}$, the right-hand side vanishes and the argument given at the beginning of Sec.~\ref{sec:ansatz} implies $\dot b_{ij}=0$, so that $\mathcal B=0$. Isotropy also sets $\mathcal J^{ij}=0$, so that (\ref{BianchiTwoForm}) is identically satisfied, and a constant $b_{ij}$ is locally pure gauge. A dynamical Kalb--Ramond sector therefore requires either anisotropic expansion or anisotropic stresses. In the remainder of this work we study the isotropic FLRW system with isotropic matter. We define the effective lapse and scale-factor responses
\bea
\mathcal E_N
&=&
-\frac{1}{a^9e^{-2\varphi}}
\frac{\delta S_{\rm mat}^{\rm red}}{\delta N},
\nn\\
\mathcal P_a
&=&
\frac{1}{9Na^8e^{-2\varphi}}
\frac{\delta S_{\rm mat}^{\rm red}}{\delta a}=\frac19G_{ij}\mathcal P^{ij}\, .
\label{ReducedMatterResponsesV}
\eea
Eq.~(\ref{BianchiLapse}) then gives the lapse equation, the trace of (\ref{BianchiMetric}) combined with (\ref{BianchiDilaton}) gives the scale-factor equation, and (\ref{BianchiDilaton}) gives the dilaton equation:
\bea
&&72H^2-36H\dot\varphi+4\dot\varphi^2=\mathcal E_N\, ,
\label{ConstrainedLapseEquationV}\\
&&-16\dot H-72H^2+4\ddot\varphi+32H\dot\varphi-4\dot\varphi^2
\nn\\
&&\qquad=\mathcal P_a\, ,
\label{ConstrainedScaleFactorEquationN1}\\
&&4\ddot\varphi-18\dot H-90H^2+36H\dot\varphi-4\dot\varphi^2
\nn\\
&&\qquad=\frac12\sigma\, ,
\label{ConstrainedDilatonEquationN1}
\eea
with $\sigma$ defined in \eqref{Sources-end}. These equations coincide with the variations of (\ref{ReducedKDefinitionV}) with respect to $N$, $a$ and $\varphi$ at $\mathcal B=0$. The consistency condition (\ref{BianchiConsistency}) becomes
\begin{equation}
	\dot{\mathcal E}_N+(9H-2\dot\varphi)\mathcal E_N+9H\,\mathcal P_a
	=
	\dot\varphi\,\sigma\, .
	\label{ConsistencyIdentity}
\end{equation}
If the traceless equation (\ref{TracelessFLRW}) is solved by anisotropic stresses, the two-form survives in the isotropic metric sector; the corresponding $\mathcal B$-dependent terms and the two-form equation are given in Appendix~\ref{app:truncation}.

\label{subsec:vacuum-check}
As a check, for vanishing matter sources the equations
\eqref{ConstrainedLapseEquationV}, \eqref{ConstrainedScaleFactorEquationN1}
and \eqref{ConstrainedDilatonEquationN1} reduce, in terms of $\beta$ and
$\bar\varphi$ of \eqref{FLRWDefinitions}, to
\begin{equation}
	\dot{\bar\varphi}^{\,2}=9\dot\beta^{\,2},
	\qquad
	\ddot\beta=\dot{\bar\varphi}\,\dot\beta,
	\qquad
	2\ddot{\bar\varphi}=\dot{\bar\varphi}^{\,2}+9\dot\beta^{\,2}.
\end{equation}
The solutions are
\begin{equation}
	a\propto|t|^{\pm1/3},
	\qquad
	\bar\varphi=-\ln|t|+\text{const},
\end{equation}
i.e., $\dot\varphi=3H$ or $\dot\varphi=6H$, with $\dot H=\mp3H^2$. These
are the standard vacuum branches of string cosmology. Both
\eqref{ConstrainedScaleFactorEquationN1} and
\eqref{ConstrainedDilatonEquationN1} are satisfied independently on
each branch.

\subsection{Homogeneous matter sources}
\label{subsec:homogeneous-sources}

From now on we consider the FLRW case with isotropic matter, given by the Carrollian limit of an ordinary perfect fluid with timelike velocity. In the upper-index representation (\ref{EMupFinite}), which we use in what follows, the matter responses associated with variations of the two spatial tensors are
\begin{equation}
	T^{\mu\nu}
	=
	w^2\rho\,\tau^\mu\tau^\nu+p\,h^{\mu\nu}+2\tau^{(\mu}\chi^{\nu)},
	\qquad
	T_{\mu\nu}
	=
	0,
	\label{CosmologicalPerfectFluids}
\end{equation}
where $\tau_\mu\chi^\mu=0$ and the $\tau\tau$ component $\varepsilon=w^2\rho$, Eq.~(\ref{KineticTauTau}), does not enter through the variation of $h_{\mu\nu}$; it is fixed by the clock source through (\ref{ClockFromStress}) and enters the field equations through $T^\mu$. Isotropy sets the homogeneous spatial vector to zero, $\chi^i=0$, and the upper-index stress response takes the form
\begin{equation}
	T^{00}=\frac{w^2\rho}{N^2},
	\qquad
	T^{0i}=0,
	\qquad
	T^{ij}=p\,h^{ij}.
	\label{UpperStressHomogeneous}
\end{equation}
The clock sources $T^\mu$ and $T_\mu$ of (\ref{Sources-3})-(\ref{Sources-4}) are, for homogeneous matter,
\begin{equation}
	T^\mu=(T^0(t),0,\ldots,0),
	\qquad
	T_\mu=(T_0(t),0,\ldots,0).
	\label{HomogeneousClockSourcesV}
\end{equation}
We keep the two clock-field responses as independent source functions while deriving the reduced responses, so that the results also apply to the lower-index representation; for the timelike fluid in the upper-index representation $T^\mu=\rho\,\tau^\mu$ and $T_\mu=0$.

Using the clock-field source definitions, the reduced matter variation
with respect to the lapse evaluated at $N=1$ can be written as
\begin{equation}
	\mathcal E_N
	=
	T^0-T_0\, ,
	\label{EffectiveLapseResponseSources}
\end{equation}
where we used $\delta\tau_0=\delta N$, $\delta\tau^0=-\delta N/N^2$ and $\Omega_c=Na^9$.
In the same way, using $\delta h_{ij}=2a\,\delta a\,\delta_{ij}$ and $\delta h^{ij}=-2a^{-3}\delta a\,\delta^{ij}$, the constrained matter response $\mathcal P_a$ is the sum of the isotropic pressures carried by $T^{ij}$ and by $T_{ij}$. For the timelike fluid in the upper-index representation only the first one is present, and
\begin{equation}
	\mathcal P_a
	=
	p\, .
	\label{EffectiveScaleResponseSources}
\end{equation}
In the lower-index representation (\ref{EMdownTimelike}), restricted to isotropic matter, $T^{\mu\nu}=T^\mu=0$, $T_{ij}=p\,h_{ij}$ and $T_0=-\rho$, and (\ref{EffectiveLapseResponseSources}) and (\ref{EffectiveScaleResponseSources}) take the same values, as required by (\ref{EffectiveEquivalence}). With the conventions of (\ref{Sources-beginning})-(\ref{Sources-end}), the same definitions applied to a perfect fluid in the relativistic theory, coupled through the string-frame measure, give $\mathcal E_N=\rho$ and $\mathcal P_a=p$. More generally, $T^0-T_0$ is the time component of the effective clock response (\ref{EffectiveT1}), which is the Carrollian energy density in the sense of \cite{Eff5}. We therefore identify
\begin{equation}
	\rho\equiv\mathcal E_N=T^0-T_0
	\label{PhysicalEnergyDensity}
\end{equation}
as the energy density that sources the cosmological equations, independently of the representation.

\subsection{Noether conservation law and continuity equation}
\label{subsec:cons-laws}

The matter equations on the cosmological background follow from two different sources: the Noether law (\ref{MatterConservation}), whose cosmological form is the consistency condition (\ref{ConsistencyIdentity}), and the kinetic laws (\ref{EMconservationup}) and (\ref{Currentconservation}). We consider the first in this subsection and the second, together with the relation between them, in Sec.~\ref{subsec:kinetic-vs-noether}.

The consistency condition depends only on the effective sources, and therefore holds in both representations of Sec.~\ref{subsec:phasespace}. With
\bea
\mathcal P_a=p\, ,
\label{PhysicalPressure}
\eea
the scale-factor equation is sourced by the pressure of the timelike fluid. It is finite and of the same order as $\rho$, Eq.~(\ref{FluidScaling}), and the equation of state of the parent fluid, $p=w_{\rm eos}\,\rho$, is preserved by the scaling (\ref{FluidScaling}). This agrees with \cite{Eff5}, where the Carroll expansion of a relativistic perfect fluid with timelike velocity keeps the pressure at leading order. The stress survives because the energy density and the pressure of the parent fluid scale in the same way; in the kinetic description of Sec.~\ref{subsec:kinetic-vs-noether} it is carried by particles whose speed is a finite fraction of the speed of light. With (\ref{PhysicalEnergyDensity}) and (\ref{PhysicalPressure}), the consistency condition (\ref{ConsistencyIdentity}) becomes the continuity equation
\bea
\dot\rho+9H(\rho+p)-2\dot\varphi\,\rho=\dot\varphi\,\sigma\, ,
\label{PhysicalContinuity}
\eea
which has the form of the string-frame continuity equation of relativistic string cosmology. Each term has a definite origin in the reparametrization identity (\ref{AppReparam}): the matter responses to the external fields multiply the time derivatives of these fields, so that the response $\mathcal P_a$ to the scale factor gives the pressure work $9Hp$ and the response $\sigma$ to the dilaton gives the energy exchange $\dot\varphi\,\sigma$ between matter and dilaton. The term $-2\dot\varphi\,\rho$ is instead due to the normalization of the sources: in terms of the weighted density, (\ref{PhysicalContinuity}) reads $\frac{d}{dt}\big(e^{-2\varphi}a^9\rho\big)+9H\,e^{-2\varphi}a^9p=e^{-2\varphi}a^9\,\dot\varphi\,\sigma$. Since (\ref{ConsistencyIdentity}) is implied by the field equations, (\ref{PhysicalContinuity}) holds for any matter that solves them, and it is not an independent equation.

In the upper-index representation the lower-index responses vanish,
\begin{equation}
	T_\mu=0\, ,\qquad T_{\mu\nu}=0\, ,
	\label{FluidLowerResponses}
\end{equation}
because the fluid action is written as a functional of $\hat g_{\mu\nu}=h_{\mu\nu}-w^{-2}\tau_\mu\tau_\nu$, i.e. of the lower-index fields $(\tau_\mu,h_{\mu\nu})$, while $\tau^\mu$ and $h^{\mu\nu}$ enter only as the functions of $(\tau_\mu,h_{\mu\nu})$ fixed by the constitutive relations (\ref{CR1})--(\ref{CR3}). Then (\ref{PhysicalEnergyDensity}) reduces to $T^0=\rho$: the energy density is entirely carried by the upper clock source, in agreement with (\ref{FluidScaling}), and its evolution is governed by the continuity equation (\ref{PhysicalContinuity}),
\begin{equation}
	\dot T^0+(9H-2\dot\varphi)T^0=-9Hp +\dot\varphi\,\sigma\, .
	\label{T0Fluid}
\end{equation}
In the lower-index representation the same equation holds for $-T_0=\rho$.

For more general matter models, in which both clock sources are genuinely present rather than being two representations of the same response, the consistency condition (\ref{PhysicalContinuity}) constrains only the combination $T^0-T_0$, and a further matter equation is required to separate the two clock sources. For instance, for matter whose upper clock source is a conserved current, $T^\mu=\lambda N^\mu$ with $\lambda$ constant, (\ref{Currentconservation}) gives $T^0=C_Te^{2\varphi}a^{-9}$ in the gauge $N=1$ and (\ref{PhysicalContinuity}) becomes
\begin{equation}
	\dot T_0+(9H-2\dot\varphi)T_0=9Hp-\dot\varphi\,\sigma\, ,
	\label{T0lower}
\end{equation}
so that the pressure work is carried by the lower clock source. This model is different from the perfect fluid considered in this work.

\subsection{Kinetic conservation laws and their compatibility with the field equations}
\label{subsec:kinetic-vs-noether}

At this point it is important to mention that the equations for the matter sector have a different status. The field equations (\ref{FieldEquations}) involve only the effective sources $\cT^{\rho\sigma}$, $\cT^\rho$, $\sigma$ and $J^{\mu\nu}$. The Noether law (\ref{MatterConservation}), and hence (\ref{PhysicalContinuity}), involves the same quantities and follows from the field equations through the Bianchi identity (\ref{BianchiIdentity}). The kinetic laws (\ref{EMconservationup}) and (\ref{Currentconservation}) are of a different kind: they follow from the Boltzmann equation (\ref{boltzmanneq}), i.e. from a model of the matter as a gas of particles, and they involve the individual moments $T^{\mu\nu}$ and $N^\mu$. They are not implied by the field equations, and they must be compatible with them once the kinetic moment is identified with the variational source.

On the cosmological ansatz the covariant derivatives in (\ref{EMconservationup}) involve the components (\ref{Connection1})--(\ref{Connection2}), with
\begin{equation}
	\Gamma^\mu_{\mu0}=\Gamma^0_{00}+\Gamma^i_{i0}=q+9H \, ,
\end{equation}
and the force term involves the extrinsic curvature (\ref{TensorialPieces}), $K_{ij}=\dot G_{ij}/(2N)$, which for FLRW is $K_{ij}=a\dot a\,\delta_{ij}/N$; the acceleration $\mathfrak a^\rho$ vanishes. The spatial components of (\ref{EMconservationup}) are identically satisfied on the homogeneous isotropic ansatz. Since $\tau^\mu K_{\mu\nu}=0$, only the spatial stress $T^{ij}=p\,h^{ij}$ enters the force term, and the temporal component becomes
\bea
&&\partial_t\Big(e^{-2\varphi}\frac{\varepsilon}{N^2}\Big)
+\big(\Gamma^\mu_{\mu 0}+\Gamma^0_{00}\big)\,e^{-2\varphi}\frac{\varepsilon}{N^2}
\nn\\
&&\quad+\frac{w^2}{N}\,e^{-2\varphi}K_{ij}T^{ij}=0 \, .
\eea
Expanding the time derivative, all contributions proportional to $q=\dot N/N$ cancel identically, and with $K_{ij}T^{ij}=9Hp/N$ we obtain
\bea
\dot\varepsilon+9H\varepsilon-2\dot\varphi\,\varepsilon+9w^2Hp=0 \, .
\label{continuityEquation}
\eea
The last term is the pressure work. It is of the same order as the others, since by (\ref{KineticTauTau}) $\varepsilon=w^2\rho$, and (\ref{continuityEquation}) is an equation for the energy density,
\bea
\dot\rho+9H(\rho+p)-2\dot\varphi\,\rho=0 \, .
\label{KineticRho}
\eea
It differs from the continuity equation (\ref{PhysicalContinuity}) only by the exchange term $\dot\varphi\,\sigma$. Since (\ref{PhysicalContinuity}) holds on every solution of the field equations, the kinetic law is compatible with them if and only if
\bea
\dot\varphi\,\sigma=0\, ,
\label{KineticCompatibility}
\eea
for any equation of state. The same holds on the Bianchi I background: there the force term is $\frac{w^2}{N}e^{-2\varphi}K_{ij}T^{ij}=\frac{w^2}{2N^2}e^{-2\varphi}\dot G_{ij}T^{ij}$, which reproduces the term $\frac12\mathcal P^{ij}\dot G_{ij}$ of the consistency condition (\ref{BianchiConsistency}) with $\mathcal P^{ij}=T^{ij}$, including anisotropic stresses.

The condition (\ref{KineticCompatibility}) is satisfied automatically by the particles described by (\ref{boltzmanneq}). They move on geodesics of $\hat g_{\mu\nu}$, and their action $-m\int ds$ does not involve the dilaton, so that $\delta S/\delta\hat\phi=0$ and $\sigma=0$. In the language of relativistic string cosmology they are minimally coupled in the string frame, with vanishing dilaton charge $\sigma_G=0$, which corresponds to $\sigma=0$ by (\ref{GVdictionary}). The dilaton term $\mathcal U_\mu$ of the Boltzmann equation does not represent a force on the particles: it compensates the factor $e^{2\varphi}$ in the normalization of the sources (\ref{Sources-beginning}), and the physical number of particles in a cell is counted with the weight $e^{-2\varphi}$. Matter with $\sigma\neq0$ would require a dilaton force in the Liouville field, which we do not consider.

It is remarkable that the force term in (\ref{LiouvilleField}) is essential in order to obtain this result. Restricting the kinetic construction to the $\mathcal{O}(1)$ connection would remove the last term of (\ref{continuityEquation}), and the moment equation would then be compatible with the field equations only if $9Hp=\dot\varphi\,\sigma$, a condition that reflects the truncation rather than a property of the matter. In the relativistic conservation law $\hat\nabla_\mu\hat T^{\mu\nu}=0$ the pressure work arises from $\hat\Gamma^0_{ij}\hat T^{ij}$, with $\hat\Gamma^0_{ij}=w^2\hat\Gamma^{(2)0}_{ij}=w^2\dot G_{ij}/(2N^2)$, see Appendix~\ref{app:truncation}, which is the term retained in (\ref{EMconservationup}). At the level of the particles, the required scaling follows from the moments: a finite $T^{ij}$ next to $T^{00}=w^2\rho/N^2$ requires spatial momenta of order $w^{-1}$ times the momentum along $\tau^\mu$, i.e. particles moving at a finite fraction of the speed of light $c=1/w$. Their momentum along $\tau^\mu$ is redshifted by the expansion through the force $-w^2\tau^\sigma K_{\mu\nu}p^\mu p^\nu$, which is of leading order. For particles at rest the spatial momenta vanish, the force term vanishes, and the matter is pressureless.

The kinetic law (\ref{Currentconservation}) of the particle current gives $\dot n+(9H-2\dot\varphi)\,n=0$ for $n=\tau_\mu N^\mu$, i.e. $n\propto e^{2\varphi}a^{-9}$. Since $N^\mu$ does not source the gravitational equations, this law is always compatible with them; it becomes relevant only when the matter model relates $N^\mu$ to the clock source. It is not affected by the force $F^\sigma$, since the divergence of a vector involves only the trace of the connection, which by (\ref{TraceGamma}) is $\partial_\mu\ln\Omega_c$ and coincides with the trace of the relativistic connection.

For a barotropic fluid, $p=w_{\rm eos}\,\rho$, the kinetic law (\ref{KineticRho}) gives
\bea
\rho(t)
=
\rho_{0}\,e^{2\varphi}\,a^{-9(1+w_{\rm eos})} \, ,
\label{energyDensitySolution}
\eea
where $\rho_0$ is an integration constant. The energy density is controlled both by the expansion of the spatial volume, with the pressure work, and by the evolution of the Carrollian dilaton. The factor $e^{2\varphi}$ is the effect of the normalization of the sources and of the dilaton term $\mathcal U_\mu$; with the dictionary (\ref{GVdictionary}) the result is $\rho_G\propto a^{-9(1+w_{\rm eos})}$, as in relativistic string cosmology. For dust, $w_{\rm eos}=0$, the energy density scales as the particle density $n$, and $\rho=\bar m\,n$ is a rest-mass density, as expected for particles at rest, whose energies are not redshifted; for radiation, $w_{\rm eos}=1/9$, $\rho\propto e^{2\varphi}a^{-10}$. For $\sigma=0$ the kinetic law coincides with the continuity equation (\ref{PhysicalContinuity}) and adds no independent equation to the field equations, but it gives the matter sources a microscopic interpretation and fixes the dilaton charge of the kinetic gas.

In summary, for isotropic matter on the FLRW background the system in the unit-lapse gauge consists of the lapse, scale-factor and dilaton equations (\ref{ConstrainedLapseEquationV})--(\ref{ConstrainedDilatonEquationN1}) and the consistency condition (\ref{ConsistencyIdentity}). For the Carrollian limit of a perfect fluid with timelike velocity, the matter responses enter through $\rho=\mathcal E_N$ and $\mathcal P_a=p$, Eqs.~(\ref{PhysicalEnergyDensity}) and (\ref{PhysicalPressure}), in either representation, and the consistency condition takes the form of the continuity equation (\ref{PhysicalContinuity}). For a gas of particles moving on geodesics of $\hat g_{\mu\nu}$, $\sigma=0$, the kinetic laws are compatible with these equations for any equation of state and give (\ref{energyDensitySolution}). The two-form is constant and drops out, as explained in Sec.~\ref{subsec:isotropic}.

\section{Comparison with relativistic string cosmology}
\label{sec:dynamics}

\subsection{Gravitational and matter sectors}
\label{subsec:carrollian-relativistic-comparison}

In the FLRW case the reduced action \eqref{ReducedKDefinitionV} can be written in terms of $\beta$ and $\bar\varphi$ of \eqref{FLRWDefinitions}, taking the diagonal form
\begin{equation}
	L_0
	=\frac{e^{-\bar\varphi}}{N}\left[
	9\dot\beta^{\,2}
	-
	\dot{\bar\varphi}^{\,2}
	+
	\mathcal B\right]\,,
	\label{eq:carrollian-kinetic-shifted}
\end{equation}
which is the isotropic case of (\ref{ReducedActionV}). As shown in Sec.~\ref{sec:ansatz}, on the whole Bianchi I ansatz (\ref{parametrization1form})--(\ref{parametrizationb}) the Carrollian reduced action coincides with the homogeneous reduction of the relativistic NS--NS action. The coincidence has a simple origin: for homogeneous fields $\hat g_{00}=-N^2/w^2$, so the limit amounts to a rescaling of the lapse, $N\to N/w$. The factor of $w$ so introduced is compensated by the shift $\hat\phi=\tfrac12\ln w+\varphi$ of the dilaton, which gives $e^{-2\hat\phi}=w^{-1}e^{-2\varphi}$, and all terms of the expansion that diverge as $w\to\infty$ vanish on the ansatz. Accordingly, (\ref{BianchiLapse})--(\ref{BianchiTwoForm}) have the same form as the relativistic Bianchi I equations of string cosmology \cite{SC1,SC3}, up to the normalization of the matter sources. In particular, the two-form equation (\ref{BianchiTwoForm}) has the same differential operator as its relativistic counterpart. The homogeneous relativistic equations are usually presented in combinations of the lapse and dilaton equations \cite{DIC6}.
Denoting by $\mathcal L$ and $\mathcal D$ the gravitational sides of
\eqref{ConstrainedLapseEquationV} and \eqref{ConstrainedDilatonEquationN1}, two such combinations are
\begin{align}
	\tfrac12(\mathcal L-\mathcal D)
	&=
	9\dot H+81H^2-2\ddot\varphi+4\dot\varphi^2-36H\dot\varphi,
	\\
	\tfrac12(\mathcal L+\mathcal D)
	&=
	2\ddot\varphi-9\left(\dot H+H^2\right),
\end{align}
At the level of the homogeneous minisuperspace equations, the Carrollian
limit therefore does not reorganize the gravitational sector. The
continuity-like identity \eqref{ConsistencyIdentity} has the same
structure in the relativistic theory. This coincidence concerns the
homogeneous reduction; it does not imply the equivalence of the
perturbation spectra or of the full set of constraints of the two theories.

The differences are instead in the matter sector. In the relativistic
theory a single energy-momentum tensor provides $\rho_G$ and $p_G$. In the
Carrollian theory there is no single tensor from which all matter
components can be obtained by ordinary index raising and lowering.
The response of the timelike Carrollian fluid can be written in the
upper-index fields, where $T^{\mu\nu}$ carries the pressure $p$ and the
momentum density $\chi^\mu$, together with a $\tau\tau$ component
$w^2\rho$ that does not enter through the variation of $h_{\mu\nu}$, and
$T^\mu$ carries the same energy density, by \eqref{ClockFromStress}, or in the lower-index
fields, where $T_{\mu\nu}$ carries the pressure and $T_\mu$ the energy and
momentum densities. Only the effective combinations
(\ref{EffectiveT2})--(\ref{EffectiveT1}) are representation independent.
Consequently:
\begin{itemize}
	\item the lapse equation is sourced by the constrained clock-field
	response $T^0-T_0$, which plays the role of the energy density;
	\item the scale-factor equation is sourced by the isotropic pressure $p$
	of the timelike fluid, carried by $T^{ij}$ or by $T_{ij}$ depending on
	the representation;
	\item the dilaton equation is written directly in terms of the dilaton
	source $\sigma$.
\end{itemize}
For the Carrollian limit of a perfect fluid, these combinations
reproduce the relativistic sources, $\rho=T^0-T_0$ and $p$, and the
consistency condition becomes the string-frame continuity equation
\eqref{PhysicalContinuity}.

It is possible to make the previous correspondence explicit. In relativistic string
cosmology \cite{SC1,SC3} matter is usually coupled minimally in the
string frame, $S_{\rm m}=\int d^{10}x\sqrt{-\hat g}\,L_G$, with sources
\begin{equation}
	\hat T_G^{\mu\nu}=\frac{2}{\sqrt{-\hat g}}\frac{\delta S_{\rm m}}{\delta\hat g_{\mu\nu}}\,,
	\qquad
	\sigma_G=-\frac{2}{\sqrt{-\hat g}}\frac{\delta S_{\rm m}}{\delta\hat\phi}\,,
	\label{GVsources}
\end{equation}
and energy density $\rho_G=-\hat T_G{}^0{}_0$ and pressure $p_G$. With this normalization of the dilaton charge, diffeomorphism invariance of $S_{\rm m}$ gives $\hat\nabla_\mu\hat T_G^{\mu\nu}=-\frac12\sigma_G\,\hat\partial^\nu\hat\phi$, whose temporal component on the FLRW background is, in cosmic time $\hat t$,
\begin{equation}
	\frac{d\rho_G}{d\hat t}+9\hat H(\rho_G+p_G)=\frac12\,\sigma_G\,\frac{d\hat\phi}{d\hat t}\, .
	\label{GVcontinuity}
\end{equation}
Since both sets of sources are derivatives of the same reduced matter action, and the reduced gravitational actions coincide, the two sets can be compared directly. With $\hat g_{\mu\nu}=h_{\mu\nu}-w^{-2}\tau_\mu\tau_\nu$ and $\hat\phi=\frac12\ln w+\varphi$, the homogeneous ansatz gives $\hat N=N/w$, $d\hat t=dt/w$ and $\hat H=wH$, and the definitions (\ref{BianchiResponses}) and (\ref{ReducedMatterResponsesV}) give
\bea
\rho&=&w^{-1}e^{2\varphi}\rho_G\, ,
\qquad
p=w^{-1}e^{2\varphi}p_G\, ,
\nn\\
\sigma&=&\frac12\,w^{-1}e^{2\varphi}\sigma_G\, .
\label{GVdictionary}
\eea
Inserting (\ref{GVdictionary}) into (\ref{GVcontinuity}) and dividing by $w^2e^{-2\varphi}$ reproduces (\ref{PhysicalContinuity}) exactly. The apparent differences between the two equations are therefore conventions. The term $-2\dot\varphi\,\rho$ of (\ref{PhysicalContinuity}) is the derivative of the factor $e^{2\varphi}$ in (\ref{GVdictionary}), which arises because our sources are normalized with respect to the measure $\Omega_c e^{-2\varphi}$, Eq.~(\ref{Sources-beginning}); the factor $\frac12$ in front of $\sigma_G$ reflects the normalization of the dilaton charge in (\ref{GVsources}); and the factors of $w$ correspond to the rescaling of the lapse and cancel. In particular, matter that does not couple to the dilaton in the sense of \cite{SC1,SC3}, $\sigma_G=0$, has $\sigma=0$, whereas a matter Lagrangian $L_{\rm matter}$ that couples to the dilaton only through the measure (\ref{matter-action}) has $\sigma=2L_{\rm matter}$ on shell and $\sigma_G\neq0$. In both theories the continuity equation contains the pressure work and the energy exchange with the dilaton with the same meaning, and the Carrollian limit does not modify it on the homogeneous background. The same holds for the particle current: on the FLRW background (\ref{Currentconservation}) gives $n\propto e^{2\varphi}a^{-9}$, which corresponds to the relativistic conservation of particle number for minimally coupled matter, $n_G\propto a^{-9}$, with $n\propto e^{2\varphi}n_G$ as in (\ref{GVdictionary}). In both theories the comoving particle number $a^9n_G\propto e^{-2\varphi}a^9n$ is conserved.

Similarly to what happens with the continuity equation, the kinetic description also agrees. In relativistic kinetic theory the moment equation of the Boltzmann equation is built with the Levi-Civita connection of the string-frame metric and reproduces the continuity equation with its pressure work for minimally coupled particles. In the Carrollian construction the Liouville field (\ref{LiouvilleField}) is the Carrollian limit of the same geodesic flow: the tensorial piece $w^2\hat\Gamma^{(2)}$ of the connection survives as a force, and the moment equation (\ref{KineticRho}) is the string-frame continuity equation with $\sigma_G=0$, i.e. $\sigma=0$, for any equation of state. With (\ref{GVdictionary}), the solution (\ref{energyDensitySolution}) is $\rho_G\propto a^{-9(1+w_{\rm eos})}$. What is specific to the Carrollian construction is the form of the flow: the particle momenta split into a component along $\tau^\mu$, transported by the Carrollian connection and redshifted by the extrinsic curvature, and spatial components suppressed by $w^{-1}$.

It is useful to compare with the Carroll limits of Einstein gravity
coupled to perfect fluids studied in \cite{deBoer,Eff5}. In \cite{deBoer},
Carroll symmetry imposes $E+P=0$ on perfect fluids with a non-vanishing
spatial velocity. A fluid at rest, as in our homogeneous background, is
not subject to this constraint. In \cite{Eff5}, the small speed of light
expansion of a relativistic perfect fluid with timelike velocity gives a
Carroll energy-momentum tensor whose energy density is the response to the
clock form and whose pressure is the response to the spatial metric. Both
are of the same order. Our identification (\ref{FluidScaling}) reproduces
this structure in NS--NS supergravity with the dilaton shift
$\hat\phi=\tfrac12\ln w+\varphi$. The response to $\tau_\mu$ carries
$\rho$, the response to $h_{\mu\nu}$ carries $p$, and the
$\tau^\mu\tau^\nu$ component of the latter drops out of the equations.
In the lower-index representation (\ref{EMdownTimelike}) the same
quantities are carried by the responses to $\tau^\mu$ and $h^{\mu\nu}$, with
the same effective sources. In \cite{Eff5} both Carrollian fluids, the
timelike and the spacelike one, are described by the responses to
$\tau_\mu$ and $h_{\mu\nu}$ only, i.e.\ in the analogue of our
upper-index representation; the distinction between them lies in the
orientation of the fluid velocity, not in the index placement of the
sources. The other Carrollian fluid of \cite{Eff5}, the limit of a
relativistic fluid with spacelike velocity, is not used in the main
text: its velocity selects a spatial direction, and for isotropic matter
it reduces to vacuum energy, $\rho=-P$, which is already contained in the
timelike fluid with $w_{\rm eos}=-1$. It has no kinetic realization in
terms of particles unless $P=0$. Its sources, kinetic description and
homogeneous equations are collected in Appendix~\ref{app:spacelike}.
As emphasized in \cite{Eff5}, such Carrollian fluids need not admit a
conventional thermodynamic description, and the energy density and
pressure should be understood as the parameters of the energy-momentum
tensor. For the timelike fluid this is explicit: the momentum density
$\chi^\mu$ enters the hydrostatic construction of \cite{Eff5} as a
Lagrange multiplier, an additional quantity not fixed by the
thermodynamics, and a gas of free massless particles in the timelike
Carroll regime does not produce an energy-momentum tensor compatible
with the first law \cite{Eff5}. In the homogeneous isotropic setting
$\chi^\mu=0$, and $\rho$ and $p$ enter our equations only as the
parameters of (\ref{EMupFinite}).

\subsection{Counting of equations and unknowns}
\label{subsec:counting}

In the unit-lapse gauge, the unknowns of the isotropic homogeneous system are $a$ and $\varphi$, together with the matter responses $p$, $\chi^i$ of the timelike fluid, the clock sources $T^0$, $T_0$ and the dilaton charge $\sigma$; isotropy sets $J^{ij}=0$ and $\dot b_{ij}=0$. Not all of them enter the equations. Isotropy sets $\chi^i=0$. The $\tau\tau$ component $\varepsilon$ of $T^{\mu\nu}$ is not an additional unknown: by \eqref{KineticTauTau} it equals $w^2\rho$. The clock sources enter only through $\rho=\mathcal E_N=T^0-T_0$, and for the timelike fluid one of them vanishes, depending on the representation. The gravitational equations therefore involve $\rho$, $\mathcal P_a=p$ and $\sigma$. The independent equations are the lapse constraint \eqref{ConstrainedLapseEquationV}, the scale-factor equation \eqref{ConstrainedScaleFactorEquationN1} and the dilaton equation \eqref{ConstrainedDilatonEquationN1}. The time derivative of the lapse constraint is implied by the remaining equations through \eqref{ConsistencyIdentity}, which therefore adds no independent equation. For the variables $(a,\varphi,\rho,p,\sigma)$ we thus have three equations for five unknowns. As in relativistic string cosmology, where $a$, $\varphi$, $\rho_G$, $p_G$ and $\sigma_G$ are constrained by three equations, two closure relations are required. For the Carrollian limit of a perfect fluid, the first one is the equation of state inherited from the parent fluid, $p=w_{\rm eos}\,\rho$, which survives the limit because of (\ref{FluidScaling}). The second one is the dilaton charge $\sigma$. For a matter Lagrangian that couples to the dilaton only through the measure (\ref{matter-action}), $\sigma=2L_{\rm matter}$ on shell, and it is otherwise an input of the matter model. Once these relations are given, the scale-factor and dilaton equations determine $a$ and $\varphi$, the lapse constraint determines $\rho$, and $\rho$ obeys the continuity equation (\ref{PhysicalContinuity}). The kinetic laws add no further equation: for a gas of particles moving on geodesics of $\hat g_{\mu\nu}$, which has $\sigma=0$, they coincide with (\ref{PhysicalContinuity}) and give (\ref{energyDensitySolution}), see Sec.~\ref{subsec:kinetic-vs-noether}. These statements refer to the homogeneous system and are conditional on the form of the matter responses proposed in Sec.~\ref{subsec:phasespace}.

\subsection{Duality and the Carrollian kinetic structure}
\label{subsec:carrollian-duality}

In terms of the generalized metric (\ref{GeneralizedMetric}), the gravitational part of the reduced action (\ref{ReducedActionV}) reads
\begin{equation}
	S_{\rm red}^{\rm grav}=\int dt\,\frac{e^{-\bar\varphi}}{N}\left[-\dot{\bar\varphi}^{\,2}-\frac18{\rm tr}\big(\dot{\mathcal M}\eta\dot{\mathcal M}\eta\big)\right],
	\label{OddAction}
\end{equation}
and it is invariant under the global transformations
\begin{equation}
	\mathcal M\longrightarrow\Omega^T\mathcal M\,\Omega\, ,
	\qquad
	\bar\varphi\longrightarrow\bar\varphi\, ,
	\qquad
	\Omega^T\eta\,\Omega=\eta\, ,
	\label{OddTransformation}
\end{equation}
with $\Omega\in O(9,9)$. The homogeneous gravity--dilaton--two-form sector of the Carrollian theory therefore inherits the full $O(9,9)$ symmetry of relativistic string cosmology \cite{SC1,SC3}, including transformations that mix the spatial metric and the Kalb--Ramond field. The transformations (\ref{OddTransformation}) map Bianchi I configurations into Bianchi I configurations, which is consistent with the fact that a general $O(9,9)$ transformation generates an anisotropic spatial metric and a non-vanishing two-form.

The standard scale-factor duality is the element $\Omega=\eta$ acting on configurations with $b_{ij}=0$, for which $\mathcal M={\rm diag}(G,G^{-1})\to{\rm diag}(G^{-1},G)$. In the FLRW case it reduces to the reflection
\begin{equation}
	\beta\longrightarrow-\beta,
	\qquad
	\bar\varphi\longrightarrow\bar\varphi,
	\label{eq:relativistic-scale-factor-reflection}
\end{equation}
that is, $a\to1/a$ at fixed shifted measure,
\begin{equation}
	a^9e^{-2\varphi}=e^{-\bar\varphi},
	\label{eq:shifted-measure-duality}
\end{equation}
which leaves (\ref{eq:carrollian-kinetic-shifted}) invariant (the reduced action is also invariant under time reversal).

The matter sector is invariant only if the matter responses (\ref{BianchiResponses}) transform appropriately under (\ref{OddTransformation}), as in the $O(D,D)$-covariant description of fluids \cite{DIC6,DIC10}. Two questions remain open: how the Carrollian matter responses, in particular the clock sources and the freedom to write them in the upper- or lower-index representation, assemble into $O(9,9)$ multiplets, and whether the relativistic $O(9,9)$ transformations admit a well-defined Carrollian limit acting on the full theory rather than only on its homogeneous reduction.

\section{Discussion}
\label{sec:discussion}

In this work we have investigated homogeneous
cosmological configurations of Carrollian NS--NS supergravity in the
presence of statistical matter. Starting from the Carrollian action obtained
through the ultra-relativistic limit of the relativistic NS--NS
theory \cite{BLP}, we constructed the matter coupling, developed a phase-space
formulation for statistical sources, and derived the corresponding
conservation laws. We then reduced the full Carrollian Lagrangian
\eqref{LagrangianFull} on a homogeneous Bianchi I ansatz, without
imposing the Carrollian compatibility conditions, and obtained the
equations governing the lapse, spatial metric, dilaton, Kalb--Ramond
field, and matter responses, together with their isotropic FLRW limit. Finally, we compared the resulting system
with relativistic string cosmology and examined its duality
properties.

The results show that, in the gravity--dilaton--two-form sector, the
homogeneous reduction of the Carrollian theory coincides with the
$O(9,9)$-invariant minisuperspace reduction of the relativistic NS--NS
theory. Within this homogeneous setting, the degeneracy of the
Carrollian spatial metric and the constraints on the clock fields change
how the matter responses are organized. For matter that depends on the
geometry only through $\hat g_{\mu\nu}$, such as the perfect fluid studied
here, the resulting homogeneous equations coincide with those of
relativistic string cosmology, Eq.~\eqref{GVdictionary}. In the following we discuss some relevant points regarding the construction, and we include an outlook for discussing relevant extensions. 

\paragraph{Matter coupling and Carrollian equations of motion.}

A central result is the construction of the matter equations from
the full action \eqref{LagrangianFull}. The definitions of the
matter sources, introduced in Sec.~\ref{sec:matter}, account for variations of
the spatial tensors, clock fields, two-form, one-form, and dilaton.
Because the Carrollian constitutive relations constrain the
geometric variables, their variations cannot in general be treated
as independent: only the combinations (\ref{EffectiveT2}) and (\ref{EffectiveT1}) are probed by the gravitational equations. The resulting matter responses therefore cannot
simply be organized as components of a single relativistic
stress-energy tensor.

This distinction is particularly important for the clock sector.
The sources $T^\mu$ and $T_\mu$ are the responses to
variations of the two clock fields. As shown by the constrained
lapse variation in Sec.~\ref{subsec:homogeneous-sources}, the lapse equation probes the combination
given in \eqref{EffectiveLapseResponseSources}, rather than either
clock source separately. The
spatial variation likewise probes the isotropic pressure through
\eqref{EffectiveScaleResponseSources}.
These results illustrate how the degeneracy of the Carrollian
geometry affects the coupling between matter and cosmological
dynamics.

For the Carrollian limit of a relativistic perfect fluid with timelike
velocity, the timelike Carrollian perfect fluid of \cite{Eff5}, we have
shown that the response can be written either through the upper-index
sources, \eqref{EMupFinite}, or through the lower-index ones,
\eqref{EMdownTimelike}, and that both give the same effective sources
\eqref{EffectiveEquivalence}. The two representations are not related by
ordinary index raising and lowering: the energy density is carried by
$T^\mu$ in one case and by $T_\mu$ in the other. They describe the same
matter and must not be added, which would count the energy density and
the pressure twice. The two-form
current and the dilaton source provide additional contributions
whose interpretation likewise depends on the underlying matter
sector.

\paragraph{Phase-space formulation and conservation laws.}

The phase-space construction in Sec.~\ref{subsec:phasespace} provides a kinetic
description of statistical matter compatible with the Carrollian
geometry. Because the trace of the Carrollian connection is a gradient, Eq.~(\ref{TraceGamma}), the Carrollian
geodesic flow preserves the coordinate-invariant measure
but not the dilaton-weighted measure
(\ref{Volume}). Requiring particle number to be conserved with respect
to the latter fixes the dilaton contribution in the Boltzmann equation
(\ref{boltzmanneq}), the Carrollian analogue of the generalized dilaton
term in Double Field Theory \cite{EN1}. Its moments give the
dilaton-weighted conservation laws
\eqref{EMconservationup} and \eqref{Currentconservation}.
The dilaton weight enters through the choice of the phase-space measure,
and it is equivalent to the rescaling (\ref{Rescaledf}) of the
distribution function. The particles move on geodesics of the parent
metric: the Liouville field contains the Carrollian connection and, as a
force, the tensorial piece $w^2\hat\Gamma^{(2)}$, which carries the
extrinsic curvature and redshifts the particle energies.

The relation between these kinetic laws and the field equations is
analyzed in Sec.~\ref{subsec:kinetic-vs-noether}. The field equations imply
the Noether law and, on the cosmological background, the continuity
equation \eqref{PhysicalContinuity}, with pressure work and dilaton
exchange. The kinetic laws are an additional input, a model of the matter
as a gas of particles. Because the clock source and the $\tau\tau$
component of $T^{\mu\nu}$ are the same relativistic quantity,
\eqref{ClockFromStress}, the kinetic law constrains the energy density,
and it is compatible with the field equations if and only if
\eqref{KineticCompatibility} holds, $\dot\varphi\,\sigma=0$. This is
automatic for particles moving on geodesics of $\hat g_{\mu\nu}$, which
carry no dilaton charge. The pressure work enters the kinetic law through
the force, and the energy density scales as
\eqref{energyDensitySolution}, which for dust is the scaling of the
particle density, $\rho=\bar m\,n$. Restricting the kinetic
construction to the $\mathcal O(1)$ connection would drop the pressure
work and spoil this compatibility for $p\neq0$. The scale-factor
equation is sourced by the pressure of the timelike fluid,
\eqref{PhysicalPressure}. When the matter is
the Carrollian limit of an ordinary perfect fluid, the identification
\eqref{FluidScaling} agrees with the small speed of light expansion of
\cite{Eff5}. The energy density is carried by the clock response, the
pressure by the response to the spatial metric, and both remain finite
and of the same order. As a result, the equation of state of the parent
fluid is preserved by the scaling \eqref{FluidScaling}. The energy density that sources the lapse
equation obeys the continuity equation \eqref{PhysicalContinuity}, which
includes the pressure work.

In the upper-index representation the lower-index responses
vanish, \eqref{FluidLowerResponses}, and the energy density is the
upper clock source, $T^0=\rho$, whose evolution \eqref{T0Fluid} is the
continuity equation with pressure work and dilaton exchange; in the
lower-index representation the same equation holds for $-T_0$. The
particle-number current, when it exists, obeys the dilaton-weighted
conservation law \eqref{Currentconservation} separately. For more
general matter models, in which both clock sources are genuinely
present, the lapse equation depends on both of them and the consistency
condition \eqref{ConsistencyIdentity} constrains only $T^0-T_0$; a
further matter equation, such as the current conservation leading to
\eqref{T0lower}, is then needed.

\paragraph{Cosmological reduction and effective dynamics.}

The Carrollian compatibility conditions cannot be imposed on a
homogeneous expanding background: the non-metricities
(\ref{NonMetricityCosmo}) vanish only for a static spatial
metric. We have therefore worked with the full Lagrangian
\eqref{LagrangianFull}, in which the $O(w^2)$ and $O(1)$ curvatures both
contribute. On the ansatz, the $O(w^2)$ connection carries the extrinsic
curvature of the constant-time slices, all terms of the expansion that
diverge as $w\to\infty$ vanish, and the Carrollian action coincides with the
relativistic one. The reduced action is given in \eqref{ReducedActionV},
and the equations of motion in
\eqref{BianchiLapse}--\eqref{BianchiTwoForm}, with the consistency
condition \eqref{BianchiConsistency}. Their FLRW limit is collected in
\eqref{ConstrainedLapseEquationV}--\eqref{ConstrainedDilatonEquationN1}
and \eqref{ConsistencyIdentity}. These equations make explicit
the distinct roles played by the clock sources, spatial pressures,
dilaton source, and two-form current. In vacuum they reproduce the
standard branches $a\propto|t|^{\pm1/3}$ of string cosmology.

The two-form contribution $\mathcal{B}$, defined in
\eqref{CosmoDefinitions}, enters the gravitational and dilaton
equations of the homogeneous system, and the two-form equation
\eqref{BianchiTwoForm} retains the Hubble- and dilaton-dependent
differential operator of the relativistic theory. However, a
time-dependent two-form is incompatible with $SO(9)$ isotropy: the
traceless part of the spatial-metric equation, \eqref{TracelessFLRW},
which is invisible in a variation with respect to a single scale factor,
forces $\dot b_{ij}=0$ for isotropic matter in nine spatial dimensions.
Kalb--Ramond dynamics therefore requires anisotropic expansion or
anisotropic stresses, which the Bianchi I reduction accommodates.

By contrast, the Carrollian one-form $A_i$ does not contribute to
the homogeneous cosmological action under the assumptions of the
present ansatz, provided that the matter Lagrangian has no explicit
dependence on $A_i$. This conclusion concerns the homogeneous
truncation only; it does not imply that the one-form is irrelevant
to the full Carrollian theory.

\paragraph{Comparison with relativistic string cosmology.}

The comparison in Sec.~\ref{subsec:carrollian-relativistic-comparison}
shows that the reduced gravity--dilaton--two-form action of the
Carrollian theory is identical to the relativistic one, and in particular
inherits its $O(9,9)$ symmetry, so that
the gravitational sides of the relativistic homogeneous equations are
recovered as linear combinations of the lapse and dilaton equations.
The Carrollian limit therefore does not reorganize the gravitational
sector at the level of the homogeneous minisuperspace equations; this
does not by itself imply the equivalence of perturbations or of the full
set of constraints. In the relativistic theory, the homogeneous equations
are expressed in terms of a single energy density and pressure. In the
Carrollian theory, the spatial stress and the clock responses enter
through the constrained combinations (\ref{EffectiveT2}) and
(\ref{EffectiveT1}), and the same matter can be described by upper- or
lower-index sources. For general Carrollian matter, which is not the limit
of a relativistic action, the Carrollian equations therefore cannot be
obtained simply by replacing the relativistic energy density and pressure
with a single Carrollian perfect-fluid pair; for the perfect fluid,
$\rho=T^0-T_0$ and $p$ suffice, as shown in
Sec.~\ref{subsec:carrollian-relativistic-comparison}.

The constrained lapse variation, which is sourced by $T^0-T_0$, and
the freedom to carry the energy density in either clock source are
features of the Carrollian variables. The comparison therefore
illustrates the continuity with the parent NS--NS theory, and the
reorganization of the matter responses introduced by the degenerate
Carrollian geometry.

The counting of equations and unknowns in
Sec.~\ref{subsec:counting} shows that, as in the
relativistic theory, two closure relations are required. For the
Carrollian perfect fluid these are the equation of state inherited from
the parent fluid and the dilaton charge of the matter.

\subsection{Outlook}
\label{subsec:outlook}

The present construction opens the door to several directions. First,
the coupled cosmological equations provide a basis for future
studies of their dynamical properties, including the consistency
of initial data and the role of the two-form and matter sources.
Such investigations should incorporate the constrained equations
and the matter conservation laws together. In particular, the
consistency condition \eqref{ConsistencyIdentity} should be analyzed for explicit
matter models.

A second direction concerns the kinetic description of matter with
dilaton charge. The particles of Sec.~\ref{subsec:phasespace} move on
geodesics of the parent metric and carry no dilaton charge, which is why
the kinetic laws are compatible with the field equations. Matter with
$\sigma\neq0$ requires a dilaton force in the Liouville field, whose
Carrollian limit remains to be constructed. Beyond the homogeneous
background, the acceleration term $w^{-2}\hat\Gamma^{(-2)}$ of the
Liouville field also contributes to the spatial moment equations, and its
role in a Carrollian kinetic theory of inhomogeneous matter deserves
further study.

A related direction concerns the microscopic origin of the matter
responses. In this work the energy-momentum tensors were proposed as the
outcome of the phase-space integration, with their form fixed by the
Carrollian limit of a relativistic perfect fluid. Constructing explicit
distribution functions that realize these moments, along the lines of
\cite{Chabirand}, would clarify the relation between the kinetic moments,
the clock sources and the hydrodynamic variables. This would help determine which features of the homogeneous
equations are universal consequences of the Carrollian geometry
and which depend on the matter content. Similarly, the construction of
Carrollian hydrodynamics out of equilibrium would be an interesting
direction to explore, if effective collision terms could be incorporated in the model.

Third, it would be interesting to have an analogue of the cosmological
Einstein equations coming from the Carrollian limit of the relativistic
ones. In this work we applied the variational principle, in agreement
with the work \cite{BLP}, but it would also be interesting to capture
the same Carrollian dynamics directly by taking the cosmological ansatz
on the relativistic equations of motion. While this path should contain
extra constraints, it is possible that under the cosmological
ansatz one finds several simplifications which might help to understand the general case. A related question is the role
of the compatibility conditions: since they are not satisfied on a
cosmological background with $H\neq0$, it would be interesting to
understand which geometric restrictions are consistent with the
Carrollian limit of the equations of motion and how they affect the
matter sector.

The duality structure also deserves further investigation. The
homogeneous gravitational sector is $O(9,9)$ invariant, but it remains
to determine how the independent Carrollian matter responses, in
particular the clock and lower-index sources, transform under these
transformations, whether the duality extends beyond the homogeneous
reduction to the full Carrollian NS--NS system, and whether it can be
derived from the ultra-relativistic limit of the relativistic
$O(9,9)$ transformations. Anisotropic Bianchi I solutions with
non-trivial two-form and anisotropic matter stresses provide a natural
setting to address these questions. Since the timelike perfect fluid
has isotropic stress, such solutions require either anisotropic
expansion or anisotropic matter. The spacelike Carrollian fluid of
Appendix~\ref{app:spacelike}, whose stress $-(\tilde E+P)u_iu_j/u^2$ is
anisotropic for a homogeneous $u_i$, is a natural source for them, with
energy balance \eqref{SpacelikeConsistency}.

Finally, it would also be interesting to explore the relation between
Carrollian cosmology and higher-derivative corrections, following the
recent construction given in \cite{Eletter} for the four-derivative
bosonic (super)gravity under the cosmological ansatz.

\acknowledgments
The authors acknowledge A. Fontanella for valuable comments on the first version of the draft. The work of R.B is supported by Vicerrectoría de Investigación y Doctorados, Universidad San Sebastián, through the postdoctoral project USS-FIN-26-PINX-03. The work of E.L is supported by the SQUASH program, co-funded by the European Union’s Marie Sklodowska-Curie COFUND action (Grant Agreement PR-14104-2) and the Republic of Slovenia. The work of N.M.G is supported by CONICET. The work of S.P.L was partially supported by DGAPA-UNAM grant IN116823 and the Sistema Nacional de Investigadoras e Investigadores (SNII), Mexico, through a Research Assistant position.

\appendix

\section{Noether identities: details}
\label{app:noether}

In this appendix we collect the steps leading to the gravitational Bianchi identity (\ref{BianchiIdentity}), to the matter identities (\ref{WardJ})--(\ref{MatterConservation}) and to their cosmological form (\ref{BianchiConsistency}).

\paragraph{Integration by parts.} The Carrollian connection (\ref{Connection}) is torsionless but not metric compatible. Its trace is nevertheless a gradient, Eq.~(\ref{TraceGamma}): the terms of (\ref{Connection}) that are antisymmetric in the two lower indices drop out of $\Gamma^\rho_{\rho\mu}$, and $\tau^\rho\tau_\rho=1$ together with (\ref{deltaOmega}) give $\Gamma^\rho_{\rho\mu}=\partial_\mu\ln\Omega_c$. Hence, for any vector $V^\mu$ and any function $F$,
\bea
\Omega_c\nabla_\rho(FV^\rho)=\partial_\rho(\Omega_cFV^\rho)\, ,
\label{AppDivergence}
\eea
and for any mixed tensor $Y^\rho{}_\lambda$ and compactly supported $\xi^\lambda$,
\bea
&&\int d^Dx\,\Omega_cF\,Y^\rho{}_\lambda\nabla_\rho\xi^\lambda\nn\\
&&\qquad=-\int d^Dx\,\Omega_c\,\xi^\lambda\nabla_\rho\big(FY^\rho{}_\lambda\big)\, .
\label{AppIBP}
\eea
Since $\Gamma$ is torsionless, the Lie derivatives of tensors can be written with $\nabla$ in place of $\partial$, as in (\ref{LieDerivatives}). The decomposition of $L_\xi b_{\mu\nu}$ follows from $h_{\mu\nu\rho}=3\partial_{[\mu}b_{\nu\rho]}$,
\bea
L_\xi b_{\mu\nu}&=&\xi^\rho\partial_\rho b_{\mu\nu}+b_{\rho\nu}\partial_\mu\xi^\rho+b_{\mu\rho}\partial_\nu\xi^\rho\nn\\
&=&\xi^\rho h_{\rho\mu\nu}+\partial_\mu(\xi^\rho b_{\rho\nu})-\partial_\nu(\xi^\rho b_{\rho\mu})\, ,
\eea
i.e. $L_\xi b=i_\xi h+d\,i_\xi b$ with $\zeta^{(\xi)}=i_\xi b$.

\paragraph{Gravitational Bianchi identity.} Using the constrained variations (\ref{ConstrainedVariations}), the diffeomorphism variation (\ref{diffeo_invariance}) becomes
\bea
0&=&\int d^Dx\,\Omega_ce^{-2\varphi}\Big(\cG^{\rho\sigma}L_\xi h_{\rho\sigma}+\cG^{\rho}L_\xi\tau_{\rho}\nn\\
&&\qquad+\cG_b^{\mu\nu}L_\xi b_{\mu\nu}+\cG_A^\mu L_\xi A_\mu+\cG_\varphi L_\xi\varphi\Big)\, .
\eea
Inserting (\ref{LieDerivatives}) and collecting the terms proportional to $\xi^\lambda$ and to $\nabla_\rho\xi^\lambda$,
\bea
0&=&\int d^Dx\,\Omega_ce^{-2\varphi}\Big(\xi^\lambda X^{(0)}_\lambda+\mathfrak G^\rho{}_\lambda\nabla_\rho\xi^\lambda\nn\\
&&\qquad+2\cG_b^{\mu\nu}\partial_\mu\zeta^{(\xi)}_\nu\Big)\, ,
\eea
with $\mathfrak G^\rho{}_\lambda$ given in (\ref{BianchiCurrent}) and $X^{(0)}_\lambda$ the right-hand side of (\ref{BianchiIdentity}) without the factor $e^{-2\varphi}$. The last term is a $b$-gauge transformation of $S_0$ with parameter $\zeta^{(\xi)}$ and vanishes by (\ref{BianchiGauge}) after one integration by parts. Applying (\ref{AppIBP}) to the second term gives (\ref{BianchiIdentity}).

\paragraph{Matter: $b$-gauge Ward identity.} Under $\delta_\zeta b_{\mu\nu}=2\partial_{[\mu}\zeta_{\nu]}$, with the matter fields transforming as $\delta_\zeta\Psi$ (trivially for $b$-gauge inert matter), invariance of (\ref{matter-action}) gives
\bea
0=\int d^Dx\Big(-2\Omega_ce^{-2\varphi}J^{\mu\nu}\partial_\mu\zeta_\nu+E_\Psi\delta_\zeta\Psi\Big)\, ,
\eea
which after integration by parts is (\ref{WardJ}). For $b$-gauge inert matter the Ward identity $\partial_\mu(\Omega_ce^{-2\varphi}J^{\mu\nu})=0$ holds off shell, exactly as (\ref{BianchiGauge}) does for the gravitational response.

\paragraph{Matter: tensorial fields.} For a matter field $\Psi$ of arbitrary tensor type, the Lie derivative is linear in $\xi$ and in its first derivative,
\bea
L_\xi\Psi=\xi^\lambda\partial_\lambda\Psi+\partial_\rho\xi^\lambda\,\frac{\partial(L_\xi\Psi)}{\partial(\partial_\rho\xi^\lambda)}\, ,
\eea
where the last factor is algebraic in $\Psi$ (for a covector $\Psi_\mu$ it equals $\delta^\rho_\mu\Psi_\lambda$, for a vector $\Psi^\mu$ it equals $-\delta^\mu_\lambda\Psi^\rho$, and so on). Hence
\bea
\int d^Dx\,E_\Psi L_\xi\Psi&=&\int d^Dx\,\xi^\lambda\mathfrak E_\lambda\, ,\nn\\
\mathfrak E_\lambda&=&E_\Psi\partial_\lambda\Psi-\partial_\rho\Big(E_\Psi\frac{\partial(L_\xi\Psi)}{\partial(\partial_\rho\xi^\lambda)}\Big)\, ,
\label{EfrakGeneral}
\eea
with the index contractions of $E_\Psi$ and $\Psi$ understood. $\mathfrak E_\lambda$ is linear in $E_\Psi$ and its first derivatives and vanishes on the matter shell. For a scalar $\mathfrak E_\lambda=E_\Psi\partial_\lambda\Psi$; for a covector $\mathfrak E_\lambda=E^\mu\partial_\lambda\Psi_\mu-\partial_\mu(E^\mu\Psi_\lambda)$; for an antisymmetric tensor $\Psi_{\mu\nu}$, $\mathfrak E_\lambda=E^{\mu\nu}\partial_\lambda\Psi_{\mu\nu}-2\partial_\mu(E^{\mu\nu}\Psi_{\lambda\nu})$. The derivative terms are the ones that modify the off-shell identity for non-scalar matter.

\paragraph{Matter: off-shell and on-shell identities.} Inserting (\ref{LieDerivatives}) in the variation (\ref{MatterVariation}) gives (\ref{CollectedVariation}). The $\Theta$ term is integrated by parts with (\ref{AppIBP}), the $\zeta^{(\xi)}$ term with $\zeta^{(\xi)}_\nu=\xi^\rho b_{\rho\nu}$,
\bea
&&-\int d^Dx\,2\Omega_ce^{-2\varphi}J^{\mu\nu}\partial_\mu\zeta^{(\xi)}_\nu\nn\\
&&\qquad=\int d^Dx\,\xi^\lambda\,2b_{\lambda\nu}\partial_\mu\big(\Omega_ce^{-2\varphi}J^{\mu\nu}\big)\, ,
\eea
and the matter term with (\ref{EfrakGeneral}). The coefficient of the arbitrary $\xi^\lambda$ is (\ref{MatterOffShell}). On the matter shell $E_\Psi=0$ removes $\mathfrak E_\lambda$ and the right-hand side of (\ref{WardJ}), and (\ref{MatterConservation}) follows. Alternatively, the field equations (\ref{FieldEquations}) set $\cG^{\rho\sigma}=\cT^{\rho\sigma}$, $\cG^\rho=\cT^\rho$, $\cG_b^{\mu\nu}=J^{\mu\nu}$, $\cG_A^\mu=J^\mu$ and $\cG_\varphi=\sigma$, so that $\mathfrak G^\rho{}_\lambda=\Theta^\rho{}_\lambda$ and $X^{(0)}_\lambda=X_\lambda$, and (\ref{BianchiIdentity}) reproduces (\ref{MatterConservation}) on the gravitational shell.

\paragraph{Cosmological reduction.} On the Bianchi I ansatz the only residual diffeomorphisms are time reparametrizations, under which $\delta N=(\xi N)^{\boldsymbol\cdot}$ and $\delta X=\xi\dot X$ for $X=(G_{ij},\varphi,b_{ij})$ and for the homogeneous matter fields. For a reparametrization-invariant reduced Lagrangian $L(N,X,\dot X)$, with no dependence on $\dot N$, $\delta L=(\xi L)^{\boldsymbol\cdot}$, and writing $\delta L=\mathcal E_N^{L}\delta N+\sum_X\mathcal E_X^{L}\delta X+\tfrac{d}{dt}\big(\sum_X\tfrac{\partial L}{\partial\dot X}\delta X\big)$ in terms of the Euler--Lagrange expressions $\mathcal E^L$, the coefficients of $\dot\xi$ and $\xi$ give
\bea
N\mathcal E_N^L&=&L-\sum_X\frac{\partial L}{\partial\dot X}\dot X\, ,\nn\\
\frac{d}{dt}\big(N\mathcal E_N^L\big)&=&\dot N\mathcal E^L_N+\sum_X\mathcal E_X^L\dot X\, .
\label{AppReparam}
\eea
Applied to the reduced matter Lagrangian, with the responses (\ref{BianchiResponses}) in the gauge $N=1$, $\mathcal E_N^{L}=-e^{-\bar\varphi}\mathcal E_N$, $\mathcal E^L_{G_{ij}}=\tfrac12e^{-\bar\varphi}\mathcal P^{ij}$, $\mathcal E^L_\varphi=-e^{-\bar\varphi}\bar\sigma$ and $\mathcal E^L_{b_{ij}}=e^{-\bar\varphi}\mathcal J^{ij}$, the second relation in (\ref{AppReparam}) is (\ref{BianchiConsistency}), with the homogeneous matter fields on shell. On this ansatz $\Omega_ce^{-2\varphi}J^{\mu\nu}$ depends only on $t$ and $J^{00}=0$, so the Ward identity (\ref{WardJ}) is identically satisfied for $b$-gauge inert matter and the two-form sector is governed by (\ref{BianchiTwoForm}) alone. We have verified (\ref{BianchiLapse})--(\ref{BianchiConsistency}) numerically for a generic reparametrization-invariant reduced matter Lagrangian.

\section{Moment equations of the Boltzmann equation}
\label{app:moments}

\paragraph{Tensorial pieces of the connection.} We derive (\ref{TensorialPieces}). From $\tau^\sigma h_{\mu\sigma}=0$ we have $\tau^\sigma\partial_\rho h_{\mu\sigma}=-h_{\mu\sigma}\partial_\rho\tau^\sigma$, and from $\tau^\rho\tau^\sigma h_{\rho\sigma}=0$ we have $\tau^\rho\tau^\sigma\partial_\mu h_{\rho\sigma}=0$. Hence
\bea
&&\tau^\sigma\big(2\partial_{(\mu}h_{\nu)\sigma}-\partial_\sigma h_{\mu\nu}\big)
\nn\\
&&\quad=-\big(\tau^\sigma\partial_\sigma h_{\mu\nu}+h_{\sigma\nu}\partial_\mu\tau^\sigma+h_{\mu\sigma}\partial_\nu\tau^\sigma\big)
\nn\\
&&\quad=-\mathcal L_\tau h_{\mu\nu}\, ,
\eea
and (\ref{GammaPieces}) gives $\hat\Gamma^{(2)\rho}_{\mu\nu}=\tau^\rho K_{\mu\nu}$ with $K_{\mu\nu}=\frac12\mathcal L_\tau h_{\mu\nu}$. Since $\mathcal L_\tau\tau^\mu=0$ and $\tau^\mu h_{\mu\nu}=0$, $\tau^\mu K_{\mu\nu}=0$, so that $\hat\Gamma^{(2)\rho}_{\rho\mu}=0$. With (\ref{TraceGamma}) and $\sqrt{-\hat g}=w^{-1}\Omega_c$, the trace of the full connection equals that of $\Gamma$, so $\hat\Gamma^{(-2)\rho}_{\rho\mu}=0$ as well. Contracting $\hat\Gamma^{(-2)}$ with $\tau^\mu\tau^\nu$ and using $\tau^\nu\tau_\nu=1$ and $h^{\rho\sigma}\tau_\sigma=0$ gives $\hat\Gamma^{(-2)\rho}_{\mu\nu}\tau^\mu\tau^\nu=-h^{\rho\sigma}\tau^\mu(\partial_\mu\tau_\sigma-\partial_\sigma\tau_\mu)=-\mathfrak a^\rho$. On the Bianchi I ansatz $K_{ij}=\dot G_{ij}/(2N)$, so that $w^2\hat\Gamma^{(2)0}_{ij}=w^2\dot G_{ij}/(2N^2)$, as in Appendix~\ref{app:truncation}, and $\hat\Gamma^{(-2)}=0$.

\paragraph{Tangent bundle.} For a phase-space density $\rho(x)$ and the Liouville field $X$ of (\ref{LiouvilleField}), the Lie derivative of the $20$-form $f\rho\,d^{10}x\,d^{10}p$ along $X$ is $\big(X(f)+f\,{\rm div}_\rho X\big)\rho\,d^{10}x\,d^{10}p$, with ${\rm div}_\rho X$ given in (\ref{divX}). Requiring that the number of particles in a cell changes only through collisions gives $X(f)+f\,{\rm div}_\rho X=C[f]$, which for $\rho=e^{-2\varphi}\Omega_c^2$ is (\ref{boltzmanneq}). The identity
\bea
&&\rho\big(X(f)+f\,{\rm div}_\rho X\big)=\partial_\mu(\rho p^\mu f)
\nn\\
&&\quad-\partial_{p^\sigma}\big(\rho\Gamma^\sigma_{\mu\nu}p^\mu p^\nu f\big)+\partial_{p^\sigma}\big(\rho F^\sigma f\big)
\label{AppDivForm}
\eea
is what allows the fibre integration: multiplying by $\Psi(x,p)$, integrating over $d^{10}p$ and discarding the momentum-space boundary term gives the transfer equation (\ref{transfer}).

For $\Psi=1$, Eqs.~(\ref{transfer}) and (\ref{TraceGamma}) give
\bea
\partial_\mu\big(\Omega_c e^{-2\varphi}N^\mu\big)=\Omega_c\nabla_\mu\big(e^{-2\varphi}N^\mu\big)
\eea
on the left-hand side. For $\Psi=p^\nu$, using $X(p^\nu)=-\Gamma^\nu_{\alpha\beta}p^\alpha p^\beta+F^\nu$, the left-hand side is
\bea
&&\partial_\mu\big(\Omega_c e^{-2\varphi}T^{\mu\nu}\big)+\Omega_c\Gamma^\nu_{\alpha\beta}e^{-2\varphi}T^{\alpha\beta}+\Omega_ce^{-2\varphi}\mathcal F^\nu
\nn\\
&&\qquad=\Omega_c\nabla_\mu\big(e^{-2\varphi}T^{\mu\nu}\big)+\Omega_ce^{-2\varphi}\mathcal F^\nu\, ,
\nn\\
&&\mathcal F^\nu\equiv\Big(w^2\tau^\nu K_{\alpha\beta}+w^{-2}\hat\Gamma^{(-2)\nu}_{\alpha\beta}\Big)T^{\alpha\beta}\, ,
\eea
where (\ref{TraceGamma}) was used again. The left-hand side equals $\Omega_c\hat\nabla_\mu(e^{-2\varphi}T^{\mu\nu})$, since the full connection differs from $\Gamma$ only by the traceless pieces (\ref{TensorialPieces}). With collisions that conserve particle number and momentum, these give (\ref{Currentconservation}) and (\ref{EMconservationup}).

\section{Truncation of the $w$-expansion on the cosmological ansatz}
\label{app:truncation}

\paragraph{Vanishing of the divergent terms.} On the Bianchi I ansatz (\ref{parametrization1form})--(\ref{parametrizationh}), the non-vanishing components of the connection (\ref{GammaExpansion}) are the $\mathcal{O}(1)$ components (\ref{Connection1})--(\ref{Connection2}) and
\bea
\hat\Gamma^{(2)0}_{ij}=\frac{\dot G_{ij}}{2N^2}\, ,
\eea
which is the relativistic component $\Gamma^0_{ij}$ absent from $\Gamma^\rho_{\mu\nu}$. On this ansatz $\hat\Gamma^{(-2)\rho}_{\mu\nu}=0$, and products $\hat\Gamma^{(2)}\hat\Gamma^{(2)}$ vanish because $\hat\Gamma^{(2)0}_{0\mu}=0$. Consequently
\bea
\hat R^{(-2)}_{\mu\nu}=0\, ,\qquad h^{ij}\hat R^{(0)}_{ij}=0\, ,\qquad \tau^\mu\tau^\nu\hat R^{(2)}_{\mu\nu}=0\, .
\eea
The $\mathcal{O}(w^{2})$ term of the expanded relativistic Lagrangian, which diverges as $w\to\infty$, therefore vanishes, as do the $\mathcal{O}(w^{-2})$ and $\mathcal{O}(w^{-4})$ terms, and the expansion truncates at $\mathcal{O}(w^0)$. The surviving terms are those of (\ref{LagrangianFull}), with $\hat R^{(2)}_{\epsilon\nu}h^{\epsilon\nu}$ carrying the extrinsic curvature $\dot G_{ij}/(2N)$ of the constant-time slices, which the limit moves from $\Gamma^0_{ij}$ into $\hat\Gamma^{(2)0}_{ij}$.

\paragraph{Two-form terms in the isotropic metric sector.} If the traceless equation (\ref{TracelessFLRW}) is solved by anisotropic stresses, the reduction of (\ref{ReducedKDefinitionV}) with $\mathcal B\neq0$ adds $-\mathcal B$ to the left-hand sides of (\ref{ConstrainedLapseEquationV}) and (\ref{ConstrainedDilatonEquationN1}) and $-\tfrac59\mathcal B$ to the left-hand side of (\ref{ConstrainedScaleFactorEquationN1}), gives the two-form equation
\bea
\ddot b_{ij}+(5H-2\dot\varphi)\dot b_{ij}=-2a^4J^{ij}\, ,
\eea
and adds the term $J^{ij}\dot b_{ij}$ to the right-hand side of (\ref{ConsistencyIdentity}).
\section{The spacelike Carrollian fluid}
\label{app:spacelike}

In this appendix we collect the results for the second Carrollian perfect fluid of \cite{Eff5}, the limit of a relativistic fluid with spacelike velocity, which is not used in the main text. We give its sources in the two representations of Sec.~\ref{subsec:phasespace}, discuss its kinetic description, and derive its equations on the Bianchi I background.

\paragraph{Sources in the two representations.} The relativistic fluid with spacelike velocity is
\bea
\hat T^{\mu\nu}&=&-(\hat{\tilde E}+\hat P)\,w^2\hat u^\mu\hat u^\nu+\hat P\,\hat g^{\mu\nu}\, ,
\nn\\
\hat g_{\mu\nu}\hat u^\mu\hat u^\nu&=&w^{-2}\, ,
\qquad
\hat u^\mu=\frac{u^\mu}{w\sqrt{u^2}}\, ,
\label{RelFluidSpacelike}
\eea
with $u^\mu$ spatial, $\tau_\mu u^\mu=0$, and $u^2\equiv h_{\mu\nu}u^\mu u^\nu\neq0$. Lowering the index with $\hat g_{\mu\nu}$ gives $\hat u_\mu=u_\mu/(w\sqrt{u^2})$ with
\bea
u_\mu=h_{\mu\nu}u^\nu\, ,
\qquad
\tau^\mu u_\mu=0 \, ,
\qquad
u^2=u_\mu h^{\mu\nu}u_\nu\, .
\label{constraint}
\eea
No null condition can be imposed on $u_\mu$: since $h^{\mu\nu}$ is positive definite on spatial covectors, $u_\mu h^{\mu\nu}u_\nu=0$ and $\tau^\mu u_\mu=0$ would force $u_\mu=0$. With the scaling $\hat{\tilde E}=w^2\tilde E$ and $\hat P=w^2P$, as in (\ref{FluidScaling}), the upper-index representation, Eq.~(\ref{LimitUp}), gives
\bea
T^{\mu\nu}&=&-w^2P\,\tau^\mu\tau^\nu+P\,h^{\mu\nu}-(\tilde E+P)\,\frac{u^\mu u^\nu}{u^2}\, ,
\nn\\
T^\mu&=&-P\,\tau^\mu\, ,
\label{EMupSpacelike}
\eea
and the lower-index representation, Eq.~(\ref{LowerFromRelativistic}), gives
\bea
T_{\mu\nu}&=&P\,h_{\mu\nu}-(\tilde E+P)\,\frac{u_\mu u_\nu}{u^2}-\frac{P}{w^2}\,\tau_\mu\tau_\nu\, ,
\nn\\
T_\mu&=&P\,\tau_\mu\, .
\label{EMdown}
\eea
Both expressions are exact, and they satisfy (\ref{ClockFromStress}) and its lower-index analogue. Inserted in (\ref{EffectiveT2}) and (\ref{EffectiveT1}), they give the same effective sources,
\bea
\cT^{\rho\sigma}=-\frac12\Big(P\,h^{\rho\sigma}-(\tilde E+P)\,\frac{u^\rho u^\sigma}{u^2}\Big)\, ,
\qquad
\cT^\rho=-P\,\tau^\rho\, ,
\label{EffectiveSpacelike}
\eea
up to the unprobed $\tau^\rho\tau^\sigma$ component. The energy density (\ref{PhysicalEnergyDensity}) of this fluid is therefore $-P$, which is the relation $E=-P$ of the spacelike Carrollian fluid of \cite{Eff5}; there it follows from the clock response $\mathcal T^\mu=Pv^\mu$ of the hydrostatic partition function and is found explicitly for a microscopic gas, and here it follows from (\ref{LimitUp}) or (\ref{LowerFromRelativistic}). The velocity term is probed by the field equations, since $u^\mu u^\nu\delta h_{\mu\nu}\neq0$ for a spatial $u^\mu$, and it drops out only when $\tilde E+P=0$. No term $2\tau_{(\mu}\chi_{\nu)}$ can appear in the leading part of $T_{\mu\nu}$: by (\ref{EffectiveT1}) it would contribute $-h^{\rho\nu}\chi_\nu$ to the effective clock response, i.e. an energy flux, which the Carroll boost Ward identity forbids \cite{Eff5}.

\paragraph{Kinetic description.} In the relativistic theory, particles that move on geodesics of $\hat g_{\mu\nu}$ obey a single kinetic conservation law, $\hat\nabla_\mu(e^{-2\varphi}\hat T^{\mu\nu})=0$. It can be derived on the tangent bundle, as in Sec.~\ref{subsec:phasespace}, or on the cotangent bundle with the Hamiltonian flow of $\frac12\hat g^{\mu\nu}p_\mu p_\nu$; since $\hat g_{\mu\nu}$ is non-degenerate, the two descriptions are related by $p_\mu=\hat g_{\mu\nu}p^\nu$ and give the same law. Its Carrollian form is (\ref{EMconservationup}), whatever the fluid. In particular, a transport field with velocity $\dot x^\mu=h^{\mu\nu}p_\nu$ built with the $\mathcal O(1)$ connection alone is not the limit of the geodesic flow: the velocity of the latter is $\hat g^{\mu\nu}p_\nu=h^{\mu\nu}p_\nu-w^2\tau^\mu\tau^\nu p_\nu$, and in the lower-index form of the relativistic law, $\hat\nabla_\mu(e^{-2\varphi}\hat g^{\mu\nu}\hat T_{\nu\rho})=0$, the term $w^2\tau^\mu\tau^\nu T_{\nu\rho}=-P\,\tau^\mu\tau_\rho$ of the spacelike fluid (\ref{EMdown}) is of the same order as $h^{\mu\nu}T_{\nu\rho}$. A conservation law of the form $\nabla_\mu(e^{-2\varphi}h^{\mu\nu}T_{\nu\rho})=0$ therefore does not follow from relativistic kinetic theory, and we do not use it.

A kinetic realization of the spacelike fluid by geodesic particles with a non-negative distribution function is strongly restricted. The moment (\ref{moments}) is positive semi-definite, $T^{\mu\nu}v_\mu v_\nu=\int(p^\mu v_\mu)^2f\,\Omega_c\,d^{10}p\geq0$ for every covector $v_\mu$. For (\ref{EMupSpacelike}), $v_\mu=\tau_\mu$ gives $-w^2P\geq0$, a spatial $v_\mu$ orthogonal to $u_\mu$ gives $P\geq0$, and $v_\mu=u_\mu$ gives $-\tilde E\geq0$. Hence
\bea
P=0\, ,
\qquad
\tilde E\leq0\, ,
\qquad
T^{\mu\nu}=-\tilde E\,\frac{u^\mu u^\nu}{u^2}\, .
\label{SpacelikeKinetic}
\eea
The vanishing of the $\tau\tau$ component, $\int(\tau_\mu p^\mu)^2f=0$, requires the distribution to be supported on momenta with $\tau_\mu p^\mu=0$, which are spacelike with respect to $\hat g_{\mu\nu}$. Such a gas has vanishing energy density, $\rho=-P=0$, and a stress along $u^\mu$. The positivity bound $\tilde E\leq0$ has no counterpart in the hydrostatic construction of \cite{Eff5}, and the spacelike fluid with $P\neq0$ has no kinetic realization in terms of particles with $f\geq0$. In the main text we therefore use the kinetic description only for the timelike fluid.

\paragraph{Homogeneous backgrounds.} The equations for the spacelike fluid on the Bianchi I background follow from the consistency condition (\ref{BianchiConsistency}), which depends only on the effective sources (\ref{EffectiveSpacelike}) and holds in both representations. With $N=1$ and matter inert under the two-form, $\mathcal E_N=-P$ and $\mathcal P^{ij}=-2\cT^{ij}=P\,G^{ij}-(\tilde E+P)u^iu^j/u^2$. With $\dot{\bar\varphi}=2\dot\varphi-\theta$, $\theta=\frac12G^{ij}\dot G_{ij}$, the condition becomes
\begin{equation}
	\dot P-2\dot\varphi\,P+(\tilde E+P)\,K_u=-\dot\varphi\,\sigma\, ,
	\qquad
	K_u\equiv\frac{\dot G_{ij}u^iu^j}{2u^2}\, ,
	\label{SpacelikeConsistency}
\end{equation}
where $K_u$ is the expansion rate along $u^i$; in the FLRW case $K_u=H$. The isotropic part of the spatial source is $\mathcal P_a=\frac19G_{ij}\mathcal P^{ij}=\frac19(8P-\tilde E)$, and its traceless part, $-(\tilde E+P)\big(u_iu_j/u^2-\tfrac19h_{ij}\big)$, is a homogeneous anisotropic stress. It sources the traceless equation (\ref{TracelessFLRW}), i.e. a dynamical two-form or an anisotropic expansion, as required in Sec.~\ref{subsec:isotropic}.

For isotropic matter the velocity term must be absent, $\tilde E+P=0$. The fluid then has $\rho=-P$ and $\mathcal P_a=P=-\rho$, i.e. the equation of state $w_{\rm eos}=-1$, and (\ref{SpacelikeConsistency}) gives, for $\sigma=0$,
\begin{equation}
	P=P_0\,e^{2\varphi}\, .
\end{equation}
By (\ref{GVdictionary}) this is a constant string-frame energy density, $\rho_G={\rm const}$: the isotropic spacelike fluid behaves as vacuum energy. This is expected, since for $\tilde E+P=0$ the relativistic tensor (\ref{RelFluidSpacelike}) reduces to $\hat P\,\hat g^{\mu\nu}$ and does not depend on the velocity; it is the same as the timelike fluid of the main text with $w_{\rm eos}=-1$. It is in line with \cite{deBoer}, where Carroll fluids with $E+P=0$ are related to dark energy and inflation. By (\ref{SpacelikeKinetic}), this vacuum-energy sector has no kinetic realization in terms of particles.

For the kinetic gas (\ref{SpacelikeKinetic}), $P=0$, Eq.~(\ref{SpacelikeConsistency}) reduces to $\tilde E\,K_u=-\dot\varphi\,\sigma$. For geodesic particles, $\sigma=0$, a non-vanishing stress therefore requires $K_u=0$: the spatial metric must not expand along $u^i$. This agrees with the force term of the Liouville field (\ref{LiouvilleField}), which redshifts the momenta along $\tau^\mu$ at the rate $w^2K_{\mu\nu}p^\mu p^\nu$ and would otherwise move the distribution away from $\tau_\mu p^\mu=0$.

\end{document}